\documentclass[aps,twocolumn,notitlepage,superscriptaddress,nofootinbib,preprintnumbers]{revtex4-2}

\usepackage{orcidlink}
\usepackage[normalem]{ulem}

\usepackage{amsmath}
\usepackage{bbm}
\usepackage{amsfonts}
\usepackage{amssymb}
\usepackage{physics}
\usepackage{slashed}
\usepackage{simplewick}
\usepackage{braket}

\usepackage{siunitx}

\usepackage{graphicx}
\usepackage{float}
\usepackage[caption=false]{subfig}

\usepackage{tikz}

\usetikzlibrary{
    calc,
    patterns,
    positioning,
    arrows.meta,
    decorations.pathmorphing,
    decorations.markings,
    shapes.geometric,
    shadows,
    shadings
}

\usepackage{feynmp-auto}
\usepackage{booktabs}
\usepackage{makecell}
\usepackage{multirow}

\usepackage{enumitem}
\usepackage{listings}

\usepackage{xcolor}

\definecolor{linkblue}{rgb}{0.15,0.30,0.55}
\definecolor{fillcolorblue}{RGB}{122,203,251} 
\definecolor{bordercolorblue}{RGB}{46,132,253} 
\definecolor{fillcolorpurple}{RGB}{171,141,246} 
\definecolor{bordercolorpurple}{RGB}{103,38,173} 
\definecolor{fillcolororange}{RGB}{246,166,119} 
\definecolor{bordercolororange}{RGB}{245,104,48} 

\usepackage{hyperref}
\hypersetup{
    colorlinks=true,
    linkcolor=black,
    citecolor=linkblue,
    urlcolor=linkblue
}

\usepackage{placeins}

\newcommand{\ub}{%
Departament de F\'isica Qu\`antica i Astrof\'isica and
Institut de Ci\`encies del Cosmos, \\
Universitat de Barcelona,
Mart\'i Franqu\`es 1,
E08028, Spain%
}

\newcommand{\MIT}{%
Center for Theoretical Physics - A Leinweber Institute, Massachusetts Institute of Technology, \\ Cambridge, MA 02139, USA
}

\usepackage{mfirstuc} 
\usepackage{todonotes} 
\newcommand{\addReviewer}[2]{
  \expandafter\newcommand\csname #1\endcsname[1]{{\textbf{ \color{#2} \capitalisewords{#1}:\,##1}}}
  \expandafter\newcommand\csname #1cor\endcsname[2]{{\color{#2} \capitalisewords{#1}:\,\st{##1}{\textbf{##2}}}}
  \expandafter\newcommand\csname #1color\endcsname{#2}
  \expandafter\newcommand\csname #1todo\endcsname[1]{{\todo[inline,color=white!70!#2, caption={}]{\textbf{\capitalisewords{#1}}: ##1}}}
}

\usepackage{tikz, marginnote} 
\newcommand{\checkedby}[1]{
\ifdefined\CROSSCHECKS
  \marginnote{
    \begin{tikzpicture}
      \foreach \x [count=\xi] in {#1} {
         \node[shape=circle,inner sep=0mm,
         minimum size=2mm,
         fill=\csname \x color\endcsname] at (\xi*3mm,0) {};
       }
    \end{tikzpicture}
  }
\else
\fi
}

\usepackage{soul,color}

\definecolor{chromeyellow}{rgb}{1.0, 0.65, 0.0}
\definecolor{DodgeBlue}{rgb}{0.118, 0.565,1.000}
\definecolor{asparagus}{rgb}{0.53, 0.66, 0.42}
\definecolor{cadmiumgreen}{rgb}{0.0, 0.42, 0.24}
\definecolor{blue(ryb)}{rgb}{0.01, 0.28, 1.0}
\definecolor{periwinkle}{RGB}{181, 146, 203}
\definecolor{turquoiseblue}{rgb}{0.02, 0.55, 0.55}
\definecolor{green1}{RGB}{50,205,50}
\definecolor{amethyst}{rgb}{0.6, 0.4, 0.8}
\definecolor{indianred}{RGB}{205,92,92}
\definecolor{applegreen}{rgb}{0.55,0.71,0.0}
\definecolor{teal}{RGB}{66, 245, 197}
\definecolor{olivegreen}{HTML}{3C8031}

\addReviewer{marti}{orange}
\addReviewer{assum}{asparagus}
\addReviewer{robert}{turquoiseblue}

\newcommand{\str}[1]{}

\begin{document}

\preprint{MIT-CTP/6198}

\title{Robust estimation of energy eigenvalues from the Hamiltonian}

\begin{abstract}
The computation of energy eigenvalues remains a non-trivial task for numerical methods like lattice field theory. One conventional approach to this task requires the estimation of two-point correlation functions using Monte Carlo techniques. These stochastic estimators commonly exhibit excited state contamination at early Euclidean times, and an exponentially bad signal-to-noise ratio at large Euclidean times. These features therefore pose challenges for robust extraction of information about low-lying energy eigenstates. In this work, we employ the variational Monte Carlo approach to determine the low-lying energy eigenvalues of the Hamiltonian. The low-energy eigenstates are represented using neural quantum states, which provide a flexible variational parameterization of the field-theory wave functional, and are optimized directly through the Hamiltonian expectation value. In this approach, the statistical uncertainty and excited state contamination can both be reduced simultaneously. Moreover, rigorous two-sided bounds on the locations of energy eigenvalues can be computed directly from the numerical data. This ensures that estimated energies are agnostic to the chosen ansatz. We verify this approach in a solvable field theory where certain two-point correlators exhibit excited state contamination and a signal-to-noise problem qualitatively similar to that encountered in quantum chromodynamics (QCD).
\end{abstract}

\author{Martí Rovira \orcidlink{0009-0004-0437-8374}}
\email{marti.rovira@icc.ub.edu}
\affiliation{\ub}

\author{Assumpta Parreño \orcidlink{0000-0001-8080-2609}}
\email{assum@fqa.ub.edu}
\affiliation{\ub}

\author{Robert J. Perry \orcidlink{0000-0002-2954-5050}}
\email{perryrobertjames@gmail.com}
\affiliation{\MIT}

\maketitle

\section{Introduction}
\label{sec:introduction}
The determination of the finite-volume (FV) energy spectrum is a central task for lattice QCD (LQCD). In addition to enabling the computation of the masses of stable hadrons~\cite{BMW:2008jgk,Kronfeld:2012uk}, it has been known for many years that indirect information about multi-particle scattering is encoded in the FV energies~\cite{Huang:1957im,Lee:1957zzb,luscher1,luscer2}. 

In the Euclidean path-integral formulation, FV energies are commonly extracted from two-point correlation functions. Given an operator $\hat{O}(t)$, where $t$ denotes Euclidean time, the two-point correlation function\footnote{Here and below, thermal effects arising from the finite temporal extent in the path integral formalism are neglected.}, 
\begin{equation}\label{eq:2-corr-functions}
C(t) = \langle 0 | \hat{O}(t)\, \hat{O}^\dagger(0) | 0 \rangle {\rm ,}
\end{equation}
is the overlap between the state obtained by applying $\hat{O}^\dagger$ to the vacuum $|0\rangle$ at $t=0$, and the state obtained by applying $\hat{O}^\dagger$ to the vacuum at $t$.

Using the completeness relation, $\mathbbm{1}=\displaystyle \sum_{n} \ket{n}\bra{n}$ and the Euclidean Heisenberg picture, $\hat{O}(t) = e^{\hat{H}t}\hat{O}(0)e^{-\hat{H}t}$ for the time evolution of the operators, it can be shown that the correlation function admits a spectral decomposition:
\begin{equation}\label{eq:2-cabt-spectral}
    \begin{aligned}
        C(t)
        &=\sum_{n} |\braket{ 0|\hat{O}|n }|^2 e^{-E_n t},
    \end{aligned}
\end{equation}
where $E_n$ are the vacuum-subtracted energies which, in the continuum limit, are $\mathcal{E}_n - \mathcal{E}_0$ where $\mathcal{E}_n$ are the energy eigenvalues of the Hamiltonian, $\hat{H}$. From this expression, it is clear that at early times, the temporal dependence of the correlation function $C(t)$ arises from a sum of decaying exponentials, and therefore is not simply related to the low-lying FV energies. 
The relative weights from these contributions are determined by the matrix elements $\braket{0|\hat{O}|n}$, and therefore depend on the choice of operator. At large times, these additional contributions are exponentially suppressed, and the temporal dependence asymptotically approaches a single exponential decay, with a decay rate given by the lowest energy in the sector of Hilbert space consistent with the quantum numbers of the operator $\hat{O}$.

However, studying the large time behavior of these correlation functions using Monte Carlo methods is not trivial. For a large class of correlators, the signal-to-noise (StN) ratio decreases exponentially in Euclidean time~\cite{parisi,lepage}. This result is true even in the case where the operator $\hat{O}$ excites an exact energy eigenstate, \textit{i.e.}, when $\hat{O}^\dagger\ket{0} \propto \ket{n}$. 
In general, the StN ratio may be shown to decay exponentially as
\begin{equation}
    \text{StN}(t) \propto \frac{|\braket{\hat{O}(t)\hat{O}^\dagger(0)}|}{\sqrt{\text{Var}[\hat{O}(t)\hat{O}^\dagger(0)]}} \propto \exp\left(-\Delta E\, t\right),
\end{equation}
where $\Delta E$ , at large times, is the difference between the ground-state energy of the correlator and half the lowest energy that appears in its variance, and therefore, depends on the physical system under consideration. 
For example, for an $A$-nucleon system, $\Delta E = A(m_N-\frac{3}{2}m_\pi)$~\cite{wagman-baryon-statistics,single-hadron-correlators}, 
where $m_N$ is the nucleon mass and $m_\pi$ is the pion mass. Spectroscopy calculations thus face a bias-variance tradeoff between early time determinations, which are precise but biased, and late time determinations, which are noisy but unbiased. 
While state-of-the-art LQCD calculations have been able to reliably compute single hadron quantities at physical values of the quark masses for more than ten years now, it is only recently, in part due to the StN problem, that the first multi-hadron calculations have been performed with quark masses corresponding to the physical pion mass.
While theoretical and algorithmic developments have progressed to the point where near-physical and physical few-hadron calculations are realistic with current-era computing, this StN problem still poses challenges for the study of larger multi-hadron systems and the majority of nuclear systems. Therefore, alternative approaches to determining the low-lying energy spectrum which do not suffer from this bias-variance tradeoff are of interest.

One such alternative approach is provided by the Hamiltonian formulation, where energy levels can be obtained directly via the variational method, without relying on the large-time behavior of a Euclidean correlation function. In this framework, a trial wave function $|\psi_{\boldsymbol\theta}\rangle$, depending on a set of variational parameters $\boldsymbol\theta = (\theta_1, \theta_2, \dots)$, is optimized by minimizing the expectation value of the Hamiltonian, following the variational principle:
\begin{equation}\label{eq:2-var-principle}
    \mathcal{E}_{\boldsymbol{\theta}} = \frac{\langle\psi_{\boldsymbol{\theta}}|\hat{H}|\psi_{\boldsymbol{\theta}} \rangle}{\langle  \psi_{\boldsymbol{\theta}} |\psi_{\boldsymbol{\theta}} \rangle}\ge \mathcal{E}_0,
\end{equation}
where the energy $\mathcal{E_{\boldsymbol{\theta}}}$ gives an upper bound on the true ground state  energy $\mathcal{E}_0$.

Since this approach relies on computing energies directly, it is natural to expect $\mathcal{E}_{\boldsymbol{\theta}}$ to exhibit systematic errors different from those of the  conventional two-point correlator approach. In fact, as will be shown below, this method avoids the trade-off between excited state contamination and statistical noise: improving the variational estimate reduces both the excited state contamination and the variance of the Monte Carlo estimate.

In particular, we employ a variational Monte Carlo (VMC) approach to study a lattice field theory. Trial wavefunctions $\ket{\psi_{\boldsymbol{\theta}}}$ are parameterized in the field basis using neural quantum states (NQS)~\cite{Carleo:2016svm, Saito:2017qpl}. This approach is motivated by the recent achievements of NQS~\cite{Keeble:2019bkv,Luo:2020stn, Luo:2021gls,Martyn:2022oll,Medvidovic:2022kii,Bender:2023gwr,Rovira:2024aqd,Apte:2024vwn,Spriggs:2025sea,Braga:2025qrt,Rouxinol:2026vjl, Rouxinol:2026eur,Park:2026jth,Bedaque:2026drs,Spriggs:2026zik,Knuttel:2026cyb,Lin:2026xgh}. The applications of these techniques to nuclear theory have been recently reviewed in Ref.~\cite{Lovato:2026erx}. These NQS are a natural choice due to their expressivity and universal approximation theorems (see, for example, Ref.~\cite{Cybenko:1989iql}). To assess the accuracy and performance of this approach, we benchmark the energy eigenvalues obtained with NQS-based VMC against those extracted from Euclidean two-point correlation functions in a simple model. 

We find that, for the model studied, NQS-based VMC yields more precise estimates of the four lowest energy levels with substantially fewer Monte Carlo samples than the two-point correlator approach. We employ residual bounds first introduced to LQCD spectroscopy calculations in Ref.~\cite{Wagman:2024rid} to rigorously bound the locations of eigenvalues in both formulations. 

The remainder of this work is organized as follows. Section~\ref{sec:hamiltonian-perspective}  introduces the alternative approach based on the Hamiltonian formulation, and Section~\ref{sec:complex-harmonic-oscillator} describes the model studied in this work. Section~\ref{sec:lagrangian-method} presents the computation of Euclidean correlation functions and the corresponding results, while Section~\ref{sec:hamiltonian-method} describes the ansatz used in the VMC approach and its results. The two methods are compared in Section~\ref{sec:comparison}, and our conclusions are presented in Section~\ref{sec:conclusion}.
\section{The Variational Monte Carlo Method}
\label{sec:hamiltonian-perspective}
In this work, we use the variational Monte Carlo approach to study the low-lying energy eigenvalues of the theory. 
To begin, let $\{\ket{q}\}$ be a set of abstract vectors which span the Hilbert space. Then we may write the completeness relation symbolically as
\begin{equation}
    \mathbbm{1}=\int \mathcal{D}q\, \ket{q}\bra{q},
\end{equation}
where $q$ is a collective index denoting the full set of quantum numbers that specify the states and $\int \mathcal{D}q$ denotes integration over continuous variables and summation over discrete variables. The VMC method starts by inserting this complete set of states into Eq.~\eqref{eq:2-var-principle}. We thus have
\begin{equation}
    \mathcal{E}_{\boldsymbol{\theta}} = \frac{1}{Z_{\boldsymbol{\theta}}} \int \mathcal{D} q \,\psi_{\boldsymbol{\theta}}^*(q) (H \psi_{\boldsymbol{\theta}})(q),
\end{equation}
where $\psi_{\boldsymbol{\theta}}(q) = \braket{q|\psi_{\boldsymbol{\theta}}}$ is the wave function in the $q$ representation, and
\begin{equation}
    Z_{\boldsymbol{\theta}} =\braket{\psi_{\boldsymbol{\theta}}|\psi_{\boldsymbol{\theta}}} = \int \mathcal{D}q \,|\psi_{\boldsymbol{\theta}}(q)|^2.
\end{equation}
Multiplying and dividing the integrand by $\psi_{\boldsymbol{\theta}}(q)$, we obtain
\begin{equation}
    \mathcal{E}_{\boldsymbol{\theta}} = \int \mathcal{D}q \hspace{1mm}p_{\boldsymbol{\theta}}(q) \hspace{1mm} \psi_{\boldsymbol{\theta}}^{-1}(q) (H \psi_{\boldsymbol{\theta}})(q),
\end{equation}
where we have identified $p_{\boldsymbol{\theta}}(q) = |\psi_{\boldsymbol{\theta}}(q)|^2 / Z_{\boldsymbol{\theta}}$ as a probability density. Writing the expectation value of a function $f(q)$ with respect to the probability density $p_{\boldsymbol{\theta}}(q)$ as 
\begin{equation}
    \braket{f}_{p_{\boldsymbol{\theta}}} = \int \mathcal{D}q\,p_{\boldsymbol{\theta}}(q)f(q),
\end{equation}
we can express the variational energy $\mathcal{E}_{\boldsymbol{\theta}}$ as
\begin{equation}
    \mathcal{E}_{\boldsymbol{\theta}} = \braket{\mathcal{E}_{\boldsymbol{\theta}}^\text{loc}(q)}_{p_{\boldsymbol{\theta}}},
\end{equation}
where $\mathcal{E}_{\boldsymbol{\theta}}^\text{loc}(q) = \psi_{\boldsymbol{\theta}}^{-1}(q) (H \psi_{\boldsymbol{\theta}})(q)$ is known as the local energy. 

For systems with many degrees of freedom, the integral defining $\mathcal{E}_{\boldsymbol\theta}$ cannot, in general, be evaluated exactly, but it can be estimated stochastically. Since $p_{\boldsymbol\theta}(q)$ is a non-negative, normalized probability distribution, Monte Carlo methods can be used to sample configurations from it, and $\mathcal{E}_{\boldsymbol\theta}$ can be estimated as\footnote{Here and below, sample statistics are denoted with the bar symbol.} 
\begin{equation}
    \overline{\mathcal{E}}_{\boldsymbol{\theta}} = \frac{1}{\text{N}_{\text{cf}}} \sum_{i=1}^{\text{N}_{\text{cf}}} \mathcal{E}_{\boldsymbol{\theta}}^\text{loc}(q_i),
\end{equation}
where $\text{N}_{\text{cf}}$ is the total number of statistically independent configurations $q_i$, which are distributed according to $p_{\boldsymbol{\theta}}(q)$. 
The statistical uncertainty of this estimate is determined by the variance of the local energy, 
\begin{equation}
    \text{Var}_{p_{\boldsymbol{\theta}}}(\mathcal{E}_{\boldsymbol{\theta}}^\text{loc}) = \left\langle|\mathcal{E}_{\boldsymbol{\theta}}^\text{loc}(q)|^2\right\rangle_{p_{\boldsymbol{\theta}}} - \left|\braket{\mathcal{E}_{\boldsymbol{\theta}}^\text{loc}(q)}_{p_{\boldsymbol{\theta}}}\right|^2.
\end{equation}
This quantity can be estimated from the samples as
\begin{equation}
    \begin{split}
        \overline{\text{Var}}_{p_{\boldsymbol{\theta}}}(\mathcal{E}_{\boldsymbol{\theta}}^\text{loc}) = \frac{\text{N}_{\text{cf}}}{\text{N}_{\text{cf}}-1}\Bigg[&\frac{1}{\text{N}_{\text{cf}}} \sum_{i=1}^{\text{N}_{\text{cf}}}  \left| \mathcal{E}_{\boldsymbol{\theta}}^\text{loc}(q_i)\right|^2 \\
        & - \left|\frac{1}{\text{N}_{\text{cf}}} \sum_{i=1}^{\text{N}_{\text{cf}}}  \mathcal{E}_{\boldsymbol{\theta}}^\text{loc}(q_i)\right|^2\Bigg].
    \end{split}
\end{equation}
The result is commonly stated as
\begin{equation}
    \mathcal{E}_{\boldsymbol{\theta}} \approx \overline{\mathcal{E}}_{\boldsymbol{\theta}} \pm \sqrt{\frac{ \overline{\text{Var}}_{p_{\boldsymbol{\theta}}}(\mathcal{E}_{\boldsymbol{\theta}}^\text{loc}) }{\text{N}_{\text{cf}}}},
\end{equation}
where the uncertainty  corresponds to a 68\% confidence interval for $\mathcal{E}_{\boldsymbol{\theta}}$.
It will be useful to note that the variance can equivalently be computed from matrix elements of the Hamiltonian as
\begin{equation}\label{eq:loc_energy_variance}
    \text{Var}_{p_{\boldsymbol{\theta}}}(\mathcal{E}_{\boldsymbol{\theta}}^\text{loc})= \frac{\braket{\psi_{\boldsymbol{\theta}}|\hat H^2|\psi_{\boldsymbol{\theta}}}}{\braket{\psi_{\boldsymbol{\theta}}|\psi_{\boldsymbol{\theta}}}} - \bigg|\frac{\braket{\psi_{\boldsymbol{\theta}}|\hat H|\psi_{\boldsymbol{\theta}}}}{\braket{\psi_{\boldsymbol{\theta}}|\psi_{\boldsymbol{\theta}}}}\bigg|^2. 
\end{equation}
Hamiltonian methods offer an alternative approach to spectroscopy that can overcome the StN limitations encountered in conventional Euclidean calculations. In particular, in the Hamiltonian framework: 
\begin{enumerate}[label=\Alph*)]
    \item the precision and state isolation are controlled by the same (implicit) parameter. Thus, driving the ansatz towards an exact eigenstate also improves the StN ratio, and 
    \item the error incurred from the use of an imperfect ansatz can be bounded using results first explored in lattice spectroscopy calculations in Ref.~\cite{Wagman:2024rid}. Thus, the Hamiltonian approach considered here offers an equally robust approach to 
    LQCD spectroscopy.
\end{enumerate}
In the following subsections, these two points are discussed in more detail.

\subsection{Precision and state isolation are controlled by the same (implicit) parameter}
To see that the computational goals of improved  statistical precision and improved state isolation are aligned, first assume that the state sought is the energy eigenstate $\ket{n}$. Consider an ansatz $\ket{\psi_{\boldsymbol{\theta}}}$, which depends on the variational parameters ${\boldsymbol{\theta}}$. Without loss of generality, we may write this state as
\begin{equation}
    \ket{\psi_{\boldsymbol{\theta}}} =  \ket{n} + r \ket{R_n},
\end{equation}
where 
\begin{equation}
    \ket{R_n} = \sum_{m \neq n} c_m \ket{m},
\end{equation}
with $|m\rangle$  the orthonormal eigenstates of $\hat{H}$, $\langle n|m\rangle = \delta_{nm}$. Written in this way, $\ket{R_n}$ represents the contamination from eigenstates other than $|n \rangle$, so that $\braket{R_n|n} = 0$. We are free to require that $\ket{R_n}$ is normalized, so that $\braket{R_n|R_n} = 1$, and $\braket{R_n|\psi_{\boldsymbol{\theta}}} = r$. 

The normalized expectation value of the Hamiltonian in this state is 
\begin{equation}
    \label{eq: var1}
    \frac{\braket{\psi_{\boldsymbol{\theta}}|\hat H|\psi_{\boldsymbol{\theta}}}}{\braket{\psi_{\boldsymbol{\theta}}|\psi_{\boldsymbol{\theta}}}} = \frac{1}{1+|r|^2}\bigg(\mathcal{E}_n+|r|^2 \braket{R_n|\hat H|R_n}\bigg),
\end{equation}
where the cross terms in the numerator vanish. From this equation, it is clear that reducing $|r|$ improves the variational estimate of the energy $\mathcal{E}_n$. 
However, in this approach, in addition to improving the purity of the state, reducing $|r|$ also reduces the variance, and thus, the statistical noise when this matrix element is estimated using Monte Carlo methods. 
We can illustrate this by writing the expression for the variance in Eq.~(\ref{eq:loc_energy_variance}), combining Eq.~(\ref{eq: var1}) with:

\begin{equation}
    \frac{\braket{\psi_{\boldsymbol{\theta}}|\hat{H}^2|\psi_{\boldsymbol{\theta}}}}{\braket{\psi_{\boldsymbol{\theta}}|\psi_{\boldsymbol{\theta}}}} = \frac{1}{1+|r|^2}\bigg(\mathcal{E}_n^2+|r|^2 \braket{R_n|\hat{H}^2|R_n}\bigg),
\end{equation}
leading to
\begin{equation}
    \begin{split}
        \text{Var}_{p_{\boldsymbol{\theta}}}(\mathcal{E}_{\boldsymbol{\theta}}^\text{loc})= \frac{|r|^2}{(1+|r|^2)^2}\bigg(v_1 + |r|^2 v_2\bigg),
    \end{split}
\end{equation}
where
\begin{align}
    v_1 &= \braket{R_n|(\hat{H}-\mathcal{E}_n)^2|R_n},
    \\
    v_2 & = \braket{R_n|\hat{H}^2|R_n} - |\braket{R_n|\hat{H}|R_n}|^2.
\end{align}
In other words, for small contamination,
$$\mathrm{Var}_{p_{\boldsymbol\theta}}(\mathcal{E}^{\rm loc}_{\boldsymbol\theta}) \simeq |r|^2\, v_1 + \mathcal{O}(|r|^4),$$
so the variance vanishes quadratically as $r \to 0$, as does the systematic error in the energy. This is the zero-variance property of VMC: improving the ansatz reduces the excited-state contamination and the statistical noise simultaneously.

\subsection{Computable two-sided bounds guarantee the presence of at least one exact eigenvalue}
\label{sec:bounds}
Recent work~\cite{Wagman:2024rid,Hackett:2024nbe,Abbott:2025yhm} has shown that certain two-sided bounds on energy eigenvalues are computable from two-point correlation function data. These bounds have been applied to constrain two-nucleon energy eigenvalues at unphysically large values of the light quark masses~\cite{Detmold:2026shh,Detmold:2026vjx}, and inform the near-threshold $\text{SU}(3)_\text{F}$ flavor-singlet scattering amplitude relevant for a study of the H-dibaryon~\cite{Detmold:2026tke}. These two-sided bounds are also computable from quantities available via the VMC approach\footnote{While we were finalizing this manuscript, two preprints~\cite{Knuttel:2026cyb,Lin:2026xgh} appeared proposing a very similar strategy to constrain the eigenvalues of the Hamiltonian from VMC calculations. }. To see this, consider a generic Hermitian operator $\hat{J}$, with eigenvalues $\{ j_n\}$, 
which is diagonal in the basis of energy eigenstates. Two natural examples are the Hamiltonian, $\hat H$, and the transfer matrix, $\hat T = e^{-\hat H}$. Then the quantity 
\begin{equation}\label{eq:2-RB-J}
    B = \frac{\braket{\psi_{\boldsymbol{\theta}}|\hat{J}^2|\psi_{\boldsymbol{\theta}}}}{\braket{\psi_{\boldsymbol{\theta}}|\psi_{\boldsymbol{\theta}}}} - \bigg|\frac{\braket{\psi_{\boldsymbol{\theta}}|\hat{J}|\psi_{\boldsymbol{\theta}}}}{\braket{\psi_{\boldsymbol{\theta}}|\psi_{\boldsymbol{\theta}}}}\bigg|^2,
\end{equation}
provides a bound on the distance between $\tilde{j} \equiv \langle\psi_{\boldsymbol\theta}|\hat{J}|\psi_{\boldsymbol\theta}\rangle/\langle\psi_{\boldsymbol\theta}|\psi_{\boldsymbol\theta}\rangle$ and the closest exact eigenvalue of $\hat{J}$, 
\begin{equation}
    \min_{j\in\{j_n\}}\left|\tilde{j}-j \right| \leq  \sqrt{B}\, .
\end{equation}
Importantly, for $\hat{J} = \hat{H}$, we have  
\begin{equation}\label{eq:2-RB-Ham}
    B = \text{Var}_{p_{\boldsymbol{\theta}}}(\mathcal{E}_{\boldsymbol{\theta}}^\text{loc}),
\end{equation}
so that at least one energy eigenvalue lies in the interval\footnote{Tighter bounds that make assumptions about the sizes of spectral gaps, known as gap bounds~\cite{Temple:1928,Kato:1949,Davis:1970,Parlett,Parlett:1995,Demmel:1997,Haas:2025,Detmold:2026vjx}, can also be calculated. Such bounds will not be explored further in this work.} 
\begin{equation}\label{eq:2-RB-window}
    [\mathcal{E}_{\boldsymbol{\theta}} - \sqrt{B}, \mathcal{E}_{\boldsymbol{\theta}} + \sqrt{B}].
\end{equation}
These bounds are directly computable from the variance of the local energy. 
\section{Case Study: Complex Harmonic Oscillator}
\label{sec:complex-harmonic-oscillator}

In this work, a $0+1$-dimensional complex scalar field theory is used to study the variational method. 
Its Hamiltonian is
\begin{equation}
\label{eq:scalar-theory-hamiltonian}
\hat{H} = \hat{\Pi}^\dagger \hat{\Pi} + M^2 \hat{\Phi}^\dagger \hat{\Phi},
\end{equation}
where $M$ is the mass, and the canonical commutation relations between the field operator, $\hat{\Phi}$ and its conjugate momentum operator, $\hat{\Pi}$ are $[ \hat{\Phi}, \hat{\Pi}] = i = [\hat{\Phi}^\dagger, \hat{\Pi}^\dagger]$, with all other commutators vanishing.
The Hamiltonian commutes with the charge operator, 
\begin{equation}
\hat{Q} = i(\hat{\Phi}\hat{\Pi} - \hat{\Phi}^\dagger\hat{\Pi}^\dagger),
\end{equation}
so we can construct simultaneous eigenstates of $\hat{H}$ and $\hat{Q}$. We can label the states by their principal quantum number, $n$, and integer charge, $Q$, the eigenvalue of $\hat{Q}$.  

Let the state $\ket{\Phi}$ be an eigenstate of $\hat{\Phi}$, so that $\hat{\Phi} \ket{\Phi} = \Phi \ket{\Phi}$, where $\Phi\in \mathbb{C}$. In order to evaluate the expectation value of the Hamiltonian in the trial ansatz, we must determine the matrix element 
\begin{equation}\label{eq:hamiltonian_position_rep}
\braket{\Phi|\hat{H}|\psi_{\boldsymbol{\theta}}}=\bigg[-\frac{\partial^2}{\partial\Phi\partial\Phi^*}+M^2|\Phi|^2\bigg]\psi_{\boldsymbol{\theta}}(\Phi) = \hat{H}(\Phi)\psi_{\boldsymbol{\theta}}(\Phi),
\end{equation}
where $\hat{H}(\Phi)$ is the Hamiltonian operator in the field representation.

It is possible to show that the theory describes the dynamics of two independent harmonic oscillators. To see this, we write the complex field in Cartesian coordinates as $\Phi = (\Phi_R + i \Phi_I)/\sqrt{2}$, where $\Phi_R, \Phi_I\in \mathbb{R}$. Then the Hamiltonian decouples as
\begin{equation}\label{eq:3-minkowski-ham}
    \hat{H}(\Phi)=\bigg(-\frac{1}{2}\frac{\partial^2}{\partial\Phi_R^2}+\frac{1}{2}M^2\Phi_R^2\bigg)+\bigg(-\frac{1}{2}\frac{\partial^2}{\partial\Phi_I^2}+\frac{1}{2}M^2\Phi_I^2\bigg).
\end{equation}

It can be shown that the energy eigenstates, $\Psi_{j}(\Phi_R,\Phi_I)$ are therefore~\cite{Rovira:2026ukp}
\begin{equation}\label{eq:3-wf-true}
    \Psi_{n+m}(\Phi_R,\Phi_I) = \psi_n(\Phi_R)\psi_m(\Phi_I),
\end{equation}
where $\psi_n(\Phi_R)$, $\psi_m(\Phi_I)$ are the wavefunctions of each harmonic oscillator stationary state
\begin{equation}\label{eq:3-CHO-exact-solutions}
    \begin{split}
        \psi_n(\Phi_{R,I}) = &\frac{1}{\sqrt{2^n n!}}\left( \frac{M}{\pi}\right)^{1/4}\mathcal{H}_n(\sqrt{M}\Phi_{R,I})\\
        &\times \exp\left(-\frac{M}{2}\Phi_{R,I}^2\right).
    \end{split}
\end{equation}
Here, $n,m$ are the principal quantum numbers of each system respectively and $\mathcal{H}_n(x)$ are the Hermite polynomials. The corresponding energy eigenvalue is $M(n+\frac{1}{2})$.
The linearity of the Hamiltonian  
implies that the energy of the system is the sum of the energies of two independent harmonic oscillators:
\begin{equation}\label{eq:3-Exacte-E-CHO}
    \mathcal{E}_j = M(n+m+1) \equiv M(j+1),
\end{equation}
where $j=n+m$.

Rather than studying the Hamiltonian directly, lattice field theory calculations conventionally use the path integral formalism to compute $n$-point correlation functions. As mentioned in Sec.~\ref{sec:hamiltonian-perspective}, the spectrum of the theory can be determined from the Euclidean time dependence of two-point correlation functions. 
In the Euclidean path integral formulation, expectation values are given by
\begin{equation}
\braket{ \hat{O} } = \frac{1}{\mathcal{Z}} \int \mathcal{D}\Phi\, e^{-S_E[\Phi]} O[\Phi],
\end{equation}
where $O[\Phi]$ is the functional corresponding to the operator $\hat{O}$, $\mathcal{Z}$ is the partition function, 
\begin{equation}
    \mathcal{Z} = \int \mathcal{D}\Phi\, e^{-S_E[\Phi]},
\end{equation}
and $S_E[\Phi]$ is the Euclidean action, which, for the theory defined in Eq.~\ref{eq:scalar-theory-hamiltonian}, takes the form:
\begin{equation}
S_E[\Phi] = \int dt \bigg\{ (\partial_t \Phi) (\partial_t \Phi^*) +  M^2 |\Phi|^2\bigg\} . 
\end{equation}

To evaluate these integrals numerically, one discretizes the Euclidean time on a lattice of $T$ sites.
The time integral is replaced by a sum over sites, the derivative by a forward finite difference, and the measure  $\mathcal{D}\Phi $ by  $\displaystyle\prod_{t}\mathrm d\Phi(t)\,\mathrm d\Phi^*(t)$. Working in lattice units, one possible discretized action is~\cite{phase-unwrapping}
\begin{equation}\label{eq:3-euclidean-action}
\begin{aligned}
S_E[\Phi] &= \sum_{t=0}^{T-1} \Bigl\{
            \left[\Phi^*(t+1)-\Phi^*(t)\right]
            \left[\Phi(t+1)-\Phi(t)\right]
        \\
        &\qquad\qquad
            + M^2 |\Phi(t)|^2
        \Bigr\},
    \end{aligned}
\end{equation}
where $t= 0,\ldots,T-1$ now labels the lattice sites and periodic boundary conditions, $\Phi(t+T)=\Phi(t)$, are imposed, such that, for $t=T$, $\Phi(T)=\Phi(0)$ in Eq.~(\ref{eq:3-euclidean-action}). 
The spectrum of the discretized theory is determined by its transfer matrix $\hat T$, which evolves the system by one lattice time step. Its eigenvalues yield the vacuum-subtracted energies~\cite{phase-unwrapping}
\begin{equation}\label{eq:3-eff-mass-anaylitic}
    E_j = 2j\,\text{arcsinh}\left(\frac{M}{2}\right),
\end{equation}
where $j$ is the label of the eigenstate.

\section{Spectroscopy from two-point correlation functions}
\label{sec:lagrangian-method}
To benchmark the VMC approach, we begin by studying the spectrum of the theory via an analysis of two-point correlation functions. To be specific, we compute a matrix of correlation functions
\begin{equation}\label{eq:4-Cab-braket}
    C_{ab}(t) = \braket{0|\hat{{O}}_a(t)\hat{{O}}_b^\dagger(0)|0},
\end{equation}
using the operators
\begin{equation}\label{eq:4-operators-def}
    \hat{{O}}_a(t) = e^{\ell_a\hat\phi(t)} - 1,
\end{equation}
where $\ell_a\in \mathbb{C}$ defines the operator. The choice of interpolating operators is motivated by the aim to study correlation functions that exhibit both excited-state contamination at small Euclidean times and an exponentially decaying StN ratio at large Euclidean times, analogous to hadron correlators in LQCD. 

For these operators, the elements of the correlation matrix in Eq.~(\ref{eq:4-Cab-braket}) can be computed exactly as
\begin{equation}
    C_{ab}(t)
    = \exp\!\big[\ell_a\ell_b^*G(t)\big]-1.
    \label{eq:exact-correlation-matrix}
\end{equation} 

Here, $G(t)=\langle\Phi(t)\Phi^\dagger(0)\rangle$ is the free lattice propagator, which, for a lattice with an even number $T$ of lattice sites and periodic boundary conditions,  reads~\cite{phase-unwrapping}
\begin{equation}
    G(t)
    = \frac{1}{T}
      \sum_{n=-T/2}^{T/2-1}
      \frac{e^{2\pi i nt/T}}
           {4\sin^2(n\pi/T)+M^2}.
    \label{eq:free-lattice-propagator}
\end{equation}
We use the exact form of the correlation matrix to study the statistical properties of the resulting residual bounds.
The eigenvalues $\lambda_k(t,t_0)$ and  eigenvectors $v_{b k}(t,t_0)$ of the correlation matrix are obtained by solving the generalized eigenvalue problem (GEVP)~\cite{Michael:1982gb,Luscher:1990ck},
\begin{equation}\label{eq:4-GEVP}
    \sum_b C_{ab}(t)v_{b k}(t,t_0)=\lambda_k(t,t_0)\sum_b C_{ab}(t_0)v_{b k}(t,t_0).
\end{equation}
The eigenvalues can be written as
\begin{equation}\label{eq:4A-GEVP-evals}
    \lambda_k(t,t_0) = \exp\left(-(t-t_0)E_k(t)\right),
\end{equation}
where $E_k(t)$ are time-dependent effective energies. 
These effective energies obey the interlacing theorem~\cite{Fleming:2023zml, Detmold:2024iwz}, which guarantees the existence of at least $k$ states with energy equal to or below $E_k(t)$ for any $t$. The eigenvector $v_{ka}(t_\text{ref}, t_0)$ for a given pair  ($t_{\text{ref}},t_0$) can be used to construct the interpolating operator
\begin{equation}
    \hat{\mathbb{O}}_k(t) = \sum_a v_{ka}(t_\text{ref}, t_0) \hat{{O}}_a(t),
\end{equation}
whose overlap with the $k$th energy eigenstate is maximized within the space spanned by the operators $\{\hat{O}_a\}$. In this context, the choice of operators $\{\hat{O}_a\}$ plays an important role, particularly when the corresponding correlation functions exhibit a poor signal-to-noise ratio. An optimized correlation matrix,
\begin{equation}\label{eq:4-principal-correlators}
\begin{split}
    \tilde{C}_{kl}(t) & = \braket{0|\hat{\mathbb{O}}_k(t) \hat{\mathbb{O}}_l^\dagger(0)|0} 
    \\
    & = \sum_{ab} v_{ka}(t_{\text{ref}},t_0) C_{ab}(t) v_{lb}^*(t_{\text{ref}},t_0),
\end{split}
\end{equation}
can be computed from these optimized interpolating operators. The diagonal elements are sometimes referred to as the principal correlators. Since the change of operator basis is linear, matrix elements of the optimized correlation matrix also admit a spectral decomposition, which in the zero-temperature limit is given by 
\begin{equation}
    \tilde{C}_{kl}(t) = \sum_n Z_{nk} Z_{nl}^* e^{-E_n t},
\end{equation}
where $Z_{nk} = \braket{0|\hat{\mathbb{O}}_k|n}$.
To study the large-time behavior of the principal correlation functions, we define the effective energy
\begin{equation} \label{eq:3-eff-mass}
    E^{(k)}(t) = -\ln \left[\frac{\tilde{C}_{kk}(t+1)}{\tilde{C}_{kk}(t)}\right],
\end{equation}
which approaches an exact energy eigenvalue at large Euclidean times.

The effective energies also admit an interpretation as expectation values of the transfer matrix, $\hat{T}$~\cite{Wagman:2024rid}, which is Hermitian and positive-definite.
To see this, consider the state 
\begin{equation}\label{eq:4-psikt-state}
    \ket{\psi_{k,t}} = \hat T^{t/2} \hat{\mathbb{O}}_k^\dagger \ket{0}
\end{equation}
obtained from acting on the vacuum with the interpolating operator $\hat{\mathbb{O}}_k^\dagger$, followed by $t/2$ iterations of the transfer matrix. 
This state can be regarded as a variational ansatz, and its norm is the principal correlator,
$\braket{\psi_{k,t}|\psi_{k,t}} = \tilde C_{kk}(t)$. By defining
\begin{equation}
\lambda^{(k)}(t) = \frac{\braket{\psi_{k,t}|\hat{T}|\psi_{k,t}}}{\braket{\psi_{k,t}|\psi_{k,t}}},
\end{equation}
it follows that
\begin{equation} 
    E^{(k)}(t) = -\ln [\lambda^{(k)}(t)],
\end{equation}
i.e., the effective energy is the negative logarithm of the variational estimate of the
transfer-matrix eigenvalue in the state $\ket{\psi_{k,t}}$. This implies that the two-sided residual bounds discussed in Sec.~\ref{sec:bounds} also apply here, with $\hat J = \hat T$. 
Note that, following the definition in Eqs.~\eqref{eq:4-principal-correlators} and \eqref{eq:4-psikt-state}, 
\begin{equation}
    \braket{\psi_{k,t}|\hat T^{x}|\psi_{k,t}}=\tilde C_{kk}(t+x).
\end{equation}
Then, the bounds can be computed as 
\begin{equation}\label{eq:4-RB-lag}
    B^{(k)}(t) =\frac{\tilde C_{kk}(t+2)}{\tilde C_{kk}(t) } - \left( \frac{\tilde C_{kk}(t+1)}{\tilde C_{kk}(t) }\right)^2,
\end{equation}
leading to a two-sided bound on the effective energy, which guarantees that at least one energy eigenvalue lies in the two-sided window: 
\begin{equation}\label{eq:4-eff-mass-window}
\left[ -\ln\left(\lambda^{(k)}(t)+\sqrt{B^{(k)}(t)}\right), -\ln\left(\lambda^{(k)}(t)-\sqrt{B^{(k)}(t)}\right)\right].
\end{equation}

\subsection{Results}
We study the complex scalar theory of Sec.~\ref{sec:complex-harmonic-oscillator} with a mass of $M=0.25$ and a temporal extent of $T = 64$, both in lattice units.
We generated $\text{N}_{\mathrm{cf}}=10^{6}$ configurations using the heatbath algorithm~\cite{Gattringer:2010zz}, which samples each site exactly from its conditional Gaussian distribution, with $10$ sweeps between saved configurations. A large ensemble is needed to resolve the correlation functions at large Euclidean times, where the StN ratio decays exponentially. Statistical uncertainties are reduced by averaging over all source times, exploiting time-translation invariance, and are estimated using the bootstrap method.

The values of $\ell_a$ in Eq.\eqref{eq:4-operators-def} are chosen heuristically to provide a set of operators with different overlaps onto the low-lying states, and no attempt was made to optimize them, since the purpose of this study is exploratory. From the resulting $4\times4$ correlation matrix we extract the four lowest levels in this sector. We used $\ell_a=\{0.5, 0.75i, -0.75i, 1\}$ with $a=1,2,3,4$.

\begin{figure}
    \centering
    \includegraphics[scale=1]{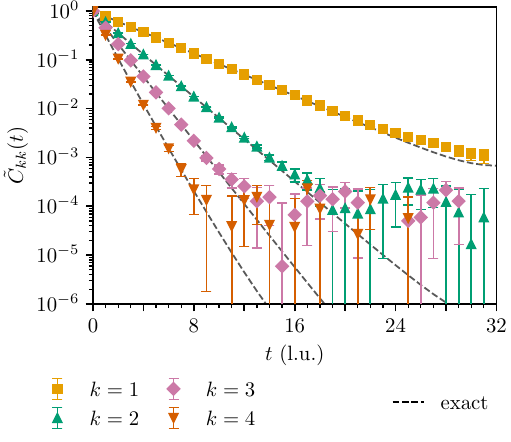}
    \caption{Principal correlators from Eq.~\eqref{eq:4-principal-correlators}. Black dashed lines are the principal correlators obtained by the exact correlation matrix in Eq.~\eqref{eq:exact-correlation-matrix}, using the same eigenvectors as in the numerical data (see text for details).
    }
    \label{fig:principal-correlators-by-k}
\end{figure}

\begin{figure}
    \centering
    \includegraphics[scale=1]{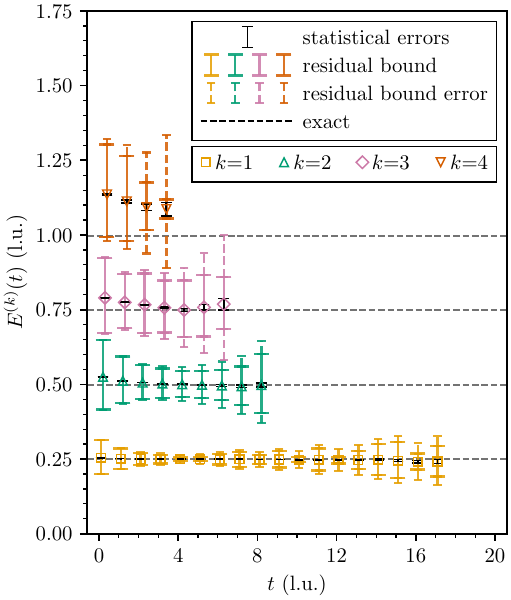}
    \caption{Effective energies obtained from the optimized correlation functions as in Eq.~\eqref{eq:4-principal-correlators}. Black error bars represent statistical uncertainties, while colored bars stand for the residual bounds. Dashed colored bars represent the errors in the corresponding residual bounds. Black dashed lines indicate the exact lattice energies in Eq.~\eqref{eq:3-eff-mass-anaylitic}. 
    For clarity, points where the half-width of the bound window exceeds $0.4 E(t)$ are omitted, and the series for the four states are shifted horizontally.} 
    \label{fig:effective-mass-k}
\end{figure}

The optimized correlation matrix $\tilde{C}_{kl}(t)$ is constructed from the GEVP eigenvectors with $(t_0,t_{\mathrm{ref}})=(0,6)$, a choice discussed in App.~\ref{subsec:t0-tref}. Figures~\ref{fig:principal-correlators-by-k} and ~\ref{fig:effective-mass-k} show the resulting principal correlators and the associated effective energies, respectively. 
For each Euclidean time separation, we compute the corresponding residual bounds using Eq.~\eqref{eq:4-RB-lag}. Since these bounds provide rigorous two-sided intervals containing a FV energy eigenvalue, we select the time separation $t^*$ for each state corresponding to the smallest two-sided window to report the corresponding energy interval, taking into account 1$\sigma$ uncertainties. 
The selection procedure is heuristic and does not affect the validity of the residual bounds. 

\begin{figure}
    \centering
\includegraphics[scale=1]{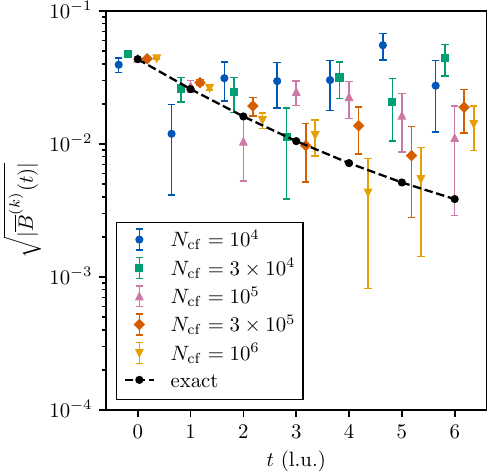}
    \caption{Square root of the residual bound as a function of the Euclidean time for $k=1$ and for different statistics. The black circles are the exact bound values (see Eq.~\ref{eq:4-RB-lag}) at each $t$, computed using the exact principal correlators. 
    }
    \label{fig:bound_vs_configs}
\end{figure}

Figure~\ref{fig:bound_vs_configs} shows $\sqrt{|\overline{B}^{(k)}(t)|}$ as a function of the Euclidean time $t$ for $k=1$ and different numbers of configurations. Increasing the number of configurations allows the numerical estimates to follow the exact result up to later times. With fewer configurations, finite-statistics effects appear earlier: the estimates saturate and deviate increasingly from the exact value, which keeps decreasing with $t$.

\section{Spectroscopy from the VMC Method}
\label{sec:hamiltonian-method}

Having now established our benchmark for precision and accuracy, we now study the theory via the VMC approach. 
The variational principle states that given a parameterized trial wavefunction, its energy expectation value, $\mathcal{E}_{\boldsymbol{\theta}}$, is a variational upper bound for the ground state of the theory $\mathcal{E}_0$ (see Eq.~\eqref{eq:2-var-principle}).
For a given ansatz, the variational parameters can be tuned to reduce a cost function,  $\mathcal{C}({\boldsymbol{\theta}})$. Each iteration of this process is called an epoch. At each epoch, the variational parameters are updated as:  
\begin{equation}\label{eq:5-grad-desc}
    {\boldsymbol{\theta}}^{\text{new}} = {\boldsymbol{\theta}}-\gamma \boldsymbol{\nabla}_{\boldsymbol{\theta}} \mathcal{C}_{\boldsymbol{\theta}},
\end{equation}
where $\gamma$ is the learning rate and $\boldsymbol{\nabla}_{\boldsymbol{\theta}} = (\partial_{\theta_1}, \partial_{\theta_2}, \dots)$ is the gradient operator in the variational space. 

A natural choice for the cost function is the variational energy, $\mathcal{C}({\boldsymbol{\theta}}) = \mathcal{E}_{\boldsymbol{\theta}}$. 
However, it is difficult to use it to target excited states. In this work, we use the folded-spectrum method~\cite{MacDonald1934,Wang1994}, in which the cost function is defined as
\begin{equation}\label{eq:5-cost-function-2}
    \mathcal{C}({\boldsymbol{\theta}}, w) = \frac{\braket{\psi_{\boldsymbol{\theta}}|(\hat{H} - w)^2|\psi_{\boldsymbol{\theta}}}}{\braket{\psi_{\boldsymbol{\theta}}|\psi_{\boldsymbol{\theta}}}},
\end{equation}
where $w$ is the target energy. It is straightforward to show that the cost function is minimized by the eigenstate of $\hat{H}$ whose eigenvalue $\mathcal E_n$ is closest to $w$.

Details on the numerical evaluation of the gradient of this expression are given in App.~\ref{app:VMC}.
In practice, we initialize several minimization runs with different $w$ chosen to converge to different energy eigenvalues. 
After choosing some initial parameters, ${\boldsymbol{\theta}}_0$, the VMC approach then follows the steps in the flowchart shown in Fig.~\ref{fig:vmc-loop}.

Before collecting samples, the Markov chain must be thermalized to reach its stationary distribution, given by $p_\theta$. Since the variational wave function changes at each epoch, the Markov chain must be rethermalized to sample from the updated probability distribution. However, for small changes in the variational wave function, this rethermalization process is relatively cheap.

The accuracy of the VMC method depends on the choice of variational ansatz. Here, we use an NQS~\cite{Carleo:2016svm, Saito:2017qpl}, in which a suitably chosen neural network parameterizes the variational wave function. This choice is natural, since universal approximation theorems guarantee that, under certain conditions, neural networks can approximate any continuous function to arbitrary accuracy. A further advantage is that derivatives of the network can be computed efficiently with automatic differentiation. We use it both to obtain the gradients with respect to the variational parameters needed for training and to compute the derivatives with respect to the canonical coordinates that enter the kinetic term of the Hamiltonian in the position representation.
\begin{figure}
    \centering
    \resizebox{0.5\textwidth}{!}{
    \begin{tikzpicture}[
    >=Stealth,
    stepbox/.style={
        rounded corners=6pt, draw=black, line width=0.6pt,
        minimum width=7.25cm, minimum height=1.25cm,
        align=center, inner xsep=5pt, inner ysep=4pt
    },
    thermal/.style={stepbox, fill=black!8},
    sample/.style={stepbox, fill=fillcolorblue!35},
    grad/.style={stepbox, fill=fillcolorpurple!35},
    update/.style={stepbox, fill=fillcolororange!35},
    num/.style={
        circle, draw=black, fill=white, line width=0.6pt,
        minimum size=0.48cm, inner sep=0pt, font=\small\bfseries
    },
    edge/.style={->, line width=0.7pt},
    title/.style={font=\small, text=black!70},
    node distance=0.5cm,
    terminal/.style={
        rounded corners=3pt, draw=black, fill=black!8,
        line width=0.6pt, inner xsep=5pt, inner ysep=3pt,
        font=\small
    }
]

\node[thermal] (s1)
    {{\small Thermalize Markov chains}\\[2pt]
     {\small Discard equilibration samples}};

\node[sample, below=of s1] (s2)
    {{\small Sample from squared wave function}\\[2pt]
     $\Phi_i \sim |\psi_{\boldsymbol{\theta}}(\Phi)|^2$};

\node[grad, below=of s2] (s3)
    {{\small Compute gradient}\\[2pt]
     $\nabla_{\boldsymbol{\theta}}\,
       \mathcal{C}(\boldsymbol{\theta},w)$};

\node[update, below=of s3] (s4)
    {{\small Update variational parameters}\\[2pt]
     $\boldsymbol{\theta}^{\text{new}}
       = \boldsymbol{\theta}
       - \gamma\,\nabla_{\boldsymbol{\theta}}\,
         \mathcal{C}(\boldsymbol{\theta},w)$};

\node[terminal, above=0.4cm of s1] (init)
    {Initial $\boldsymbol{\theta}_0$};

\node[terminal, below=0.4cm of s4] (conv)
    {Converged values of $\boldsymbol{\theta}^{*}$};

\foreach \s/\n in {s1/1, s2/2, s3/3, s4/4}
    \node[num] at (\s.north west) {\n};

\draw[edge] (init.south) -- (s1.north);
\draw[edge] (s1.south) -- (s2.north);
\draw[edge] (s2.south) -- (s3.north);
\draw[edge] (s3.south) -- (s4.north);
\draw[edge] (s4.south) -- (conv.north);

\draw[edge, rounded corners=6pt]
    (s4.east) -- ++(0.55,0)
    |- node[pos=0.25, sloped, below=1pt, title]
       {$\boldsymbol{\theta}
          \leftarrow \boldsymbol{\theta}^{\text{new}}$
        \quad ($+1$ epoch)}
    (s1.east);

\end{tikzpicture}}
    \caption{Variational Monte Carlo flowchart.}
    \label{fig:vmc-loop}
\end{figure}
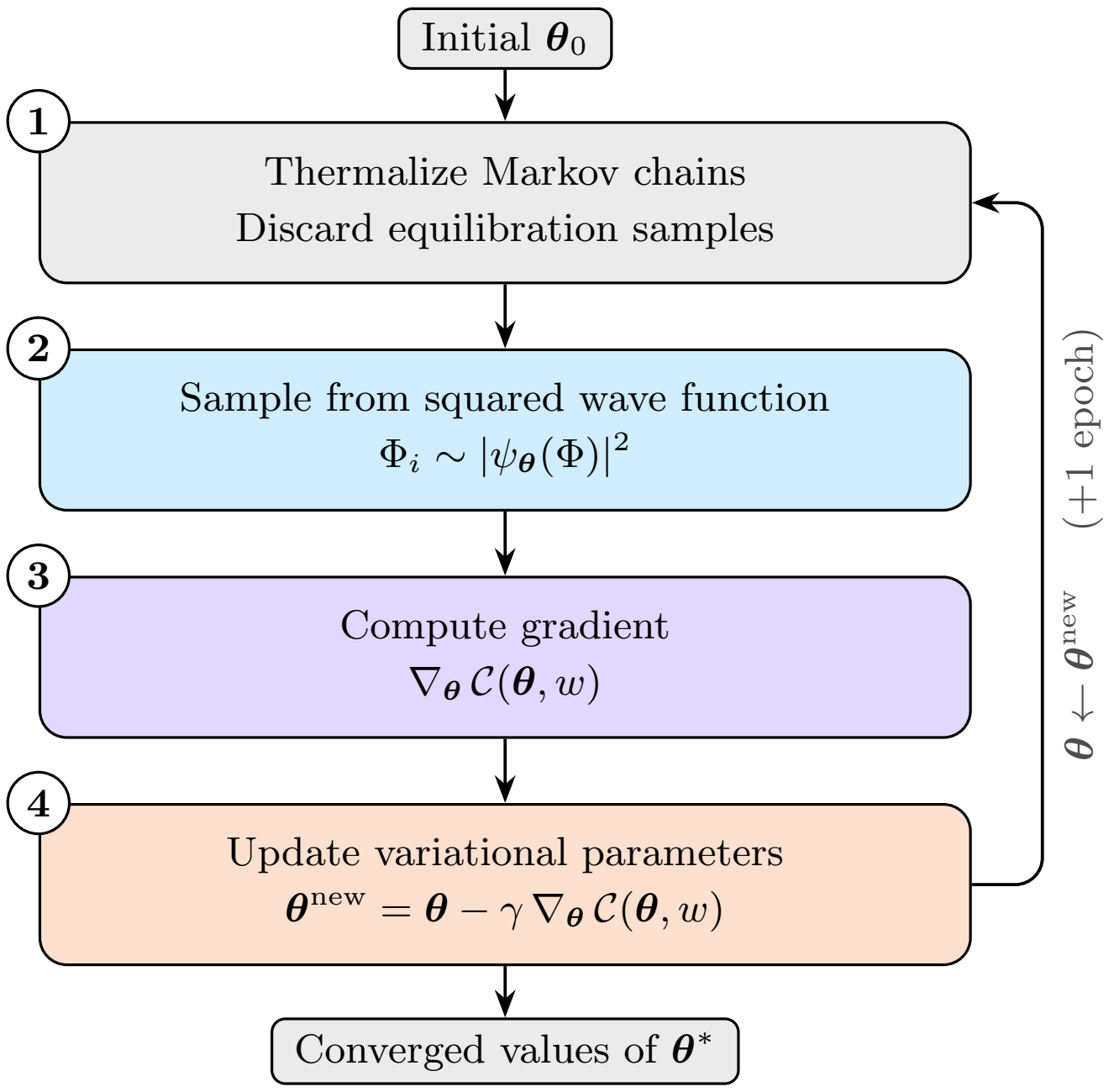
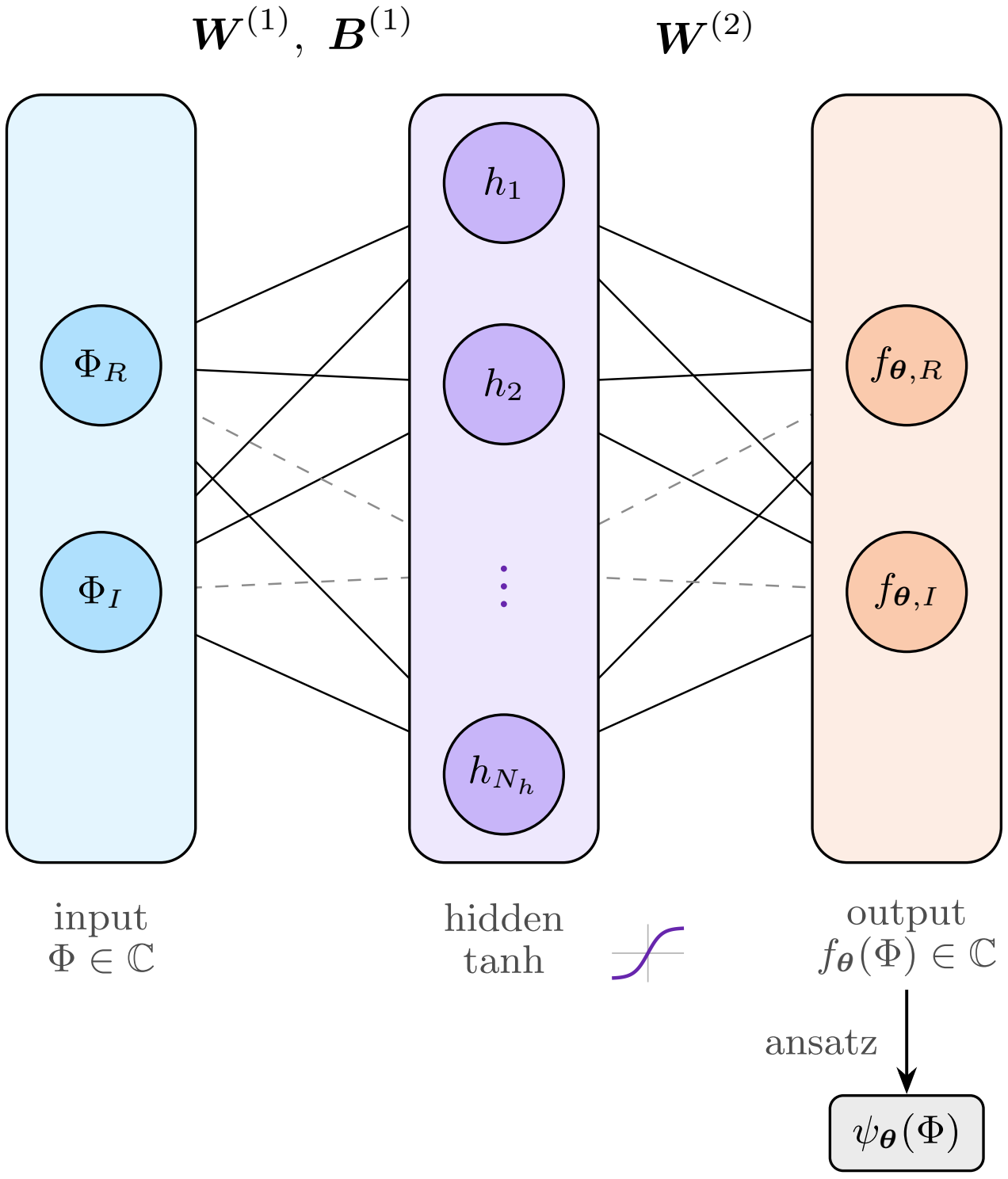
\begin{figure}
    \centering
    \resizebox{0.5\textwidth}{!}{
%
\usetikzlibrary{arrows.meta,positioning,calc,backgrounds}%
\providecolor{fillcolorblue}{RGB}{122,203,251}%
\providecolor{bordercolorblue}{RGB}{46,132,253}%
\providecolor{fillcolorpurple}{RGB}{171,141,246}%
\providecolor{bordercolorpurple}{RGB}{103,38,173}%
\providecolor{fillcolororange}{RGB}{246,166,119}%
\providecolor{bordercolororange}{RGB}{245,104,48}%
\begin{tikzpicture}[
    >=Stealth,
    neuron/.style={circle, minimum size=0.95cm, inner sep=0pt, line width=0.6pt},
    inneuron/.style={neuron, draw=black, fill=fillcolorblue!60},
    hid/.style={neuron, draw=black, fill=fillcolorpurple!65},
    outneuron/.style={neuron, draw=black, fill=fillcolororange!60},
    block/.style={rounded corners=3pt, inner xsep=5pt, inner ysep=4pt,
                  line width=0.6pt},
    edge/.style={->, line width=0.7pt},
    conn/.style={line width=0.45pt, draw=black},
    panel/.style={rounded corners=8pt, line width=0.6pt, minimum width=1.5cm, minimum height=6.1cm},
    layerlabel/.style={font=\small, text=black!70, align=center},
    param/.style={font=\normalsize},
]
\def\xin{0}
\def\xhid{3.2}
\def\xout{6.4}

\node[inneuron] (i1) at (\xin, 1.1)  {$\Phi_R$};
\node[inneuron] (i2) at (\xin,-0.7)  {$\Phi_I$};

\node[hid] (h1) at (\xhid, 2.55) {$h_1$};
\node[hid] (h2) at (\xhid, 0.95) {$h_2$};
\node[font=\Large, text=bordercolorpurple] (hd) at (\xhid,-0.55) {$\vdots$};
\node[hid] (hN) at (\xhid,-2.15) {$h_{N_h}$};

\node[outneuron] (o1) at (\xout, 1.1)  {$f_{{\boldsymbol{\theta}},R}$};
\node[outneuron] (o2) at (\xout,-0.7)  {$f_{{\boldsymbol{\theta}},I}$};

\node[block, draw=black, fill=black!8] (psi) at (\xout, -5) {$\psi_{\boldsymbol{\theta}}(\Phi)$};

\begin{scope}[on background layer]
  \foreach \a in {i1,i2}
    \foreach \b in {h1,h2,hN}
      \draw[conn] (\a) -- (\b);
  \foreach \a in {h1,h2,hN}
    \foreach \b in {o1,o2}
      \draw[conn] (\a) -- (\b);
  \foreach \a in {i1,i2} \draw[conn, draw=black!45, dashed] (\a) -- (hd);
  \foreach \b in {o1,o2} \draw[conn, draw=black!45, dashed] (hd) -- (\b);

  \node[panel, fill=fillcolorblue!20,   draw=black] (Pin) at (\xin, 0.2) {};
  \node[panel, fill=fillcolorpurple!20, draw=black] (Phid) at (\xhid, 0.2) {};
  \node[panel, fill=fillcolororange!20, draw=black] (Pout) at (\xout, 0.2) {};
\end{scope}

\draw[edge] ($(Pout.south)+(0,-1)$) -- node[left=3pt, font=\small, text=black!70] {ansatz}
  (psi.north);

\node[param] at ($(\xin,3.75)!0.5!(\xhid,3.75)$) {$\boldsymbol{W}^{(1)},\ \boldsymbol{B}^{(1)}$};
\node[param] at ($(\xhid,3.75)!0.5!(\xout,3.75)$) {$\boldsymbol{W}^{(2)}$};

\node[layerlabel] at (\xin,-3.45)  {input\\[-1pt]$\Phi\in\mathbb{C}$};
\node[layerlabel] (hl) at (\xhid,-3.45) {hidden\\[-1pt]$\tanh$};
\node[layerlabel] at (\xout,-3.45) {output\\[-1pt]$f_{\boldsymbol{\theta}}(\Phi)\in\mathbb{C}$};

\begin{scope}[shift={($(hl.east)+(0.55,-0.12)$)}, x=0.22cm, y=0.2cm]
  \draw[black!30, line width=0.3pt] (-1.3,0) -- (1.3,0);
  \draw[black!30, line width=0.3pt] (0,-1.15) -- (0,1.15);
  \draw[bordercolorpurple, line width=0.8pt, domain=-1.3:1.3, samples=30, smooth]
    plot (\x, {tanh(2*\x)});
\end{scope}
\end{tikzpicture}%
}
    \caption{NQS architecture used in this work, with two inputs ($\Phi_R$, $\Phi_I$) and a single hidden layer of $N_h$ nodes with $\tanh$ activation functions. The two outputs give the real and imaginary parts of $f_{\boldsymbol{\theta}}$.
    }
    \label{fig:ansatz-cho-nhid-1}
\end{figure}

For the system studied here, we use a Jastrow-type product ansatz given by 

\begin{equation}\label{eq:5-ansatz-GS}
    \begin{split}
        \psi_{\boldsymbol{\theta}}(\Phi_R,\Phi_I) = &P_k(\Phi_R,\Phi_I) \exp\left(-\frac{1}{2}M\left(\Phi_R^2+\Phi_I^2\right)\right) \\
        &\times \exp\left(f_{\boldsymbol{\theta}}\left(\Phi_R,\Phi_I\right)\right),
    \end{split}
\end{equation}
where $P_k(\Phi_R,\Phi_I) \propto \mathcal{H}_{n}(\sqrt{M}\Phi_R)\mathcal{H}_{m}(\sqrt{M}\Phi_I)$, with $\mathcal{H}_n (x)$ the Hermite polynomial (see Eq. \eqref{eq:3-CHO-exact-solutions}). The function $f_{\boldsymbol{\theta}}$ is the neural network depicted in Fig.~\ref{fig:ansatz-cho-nhid-1}. The variational parameters are its weights and biases, ${\boldsymbol{\theta}}=( \boldsymbol{W}^{(1)}, \boldsymbol{B}^{(1)}, \boldsymbol{W}^{(2)} )$.

\begin{figure}
  \centering
    \includegraphics[width=\columnwidth]{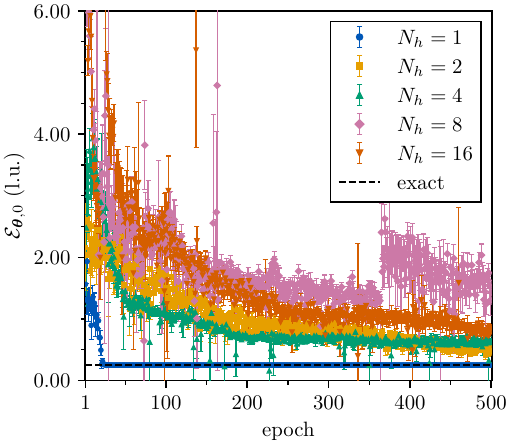}
  \caption{
    Variational estimate of the energy for the ground state ($j=0$) as a function of the training epoch for different numbers of hidden nodes $N_h$. Error bars indicate statistical uncertainty. The exact solution $\mathcal{E}_0=M$ is plotted as a black dashed line. 
  }
  \label{fig:variational-energy-nhid-gs-convergence}
\end{figure}
\begin{figure}
    \centering
    \includegraphics[scale=1]{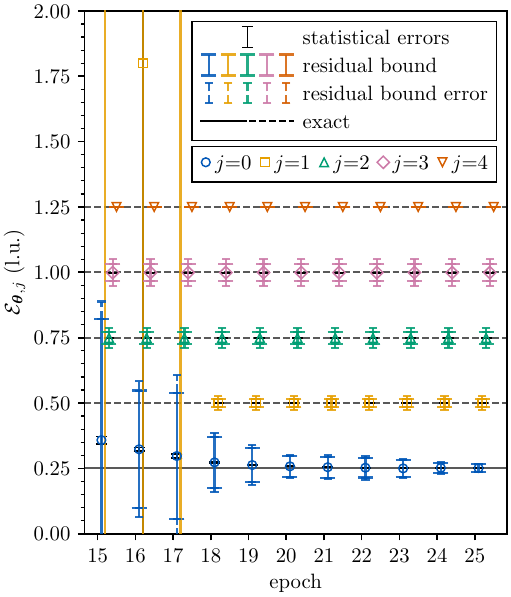}
    \caption{Variational energy estimates as a function of the training epoch for each state $j$. Black error bars show the statistical uncertainties and colored bars the residual bounds; dashed colored bars indicate the statistical uncertainties of the residual bounds. Horizontal black lines mark the exact energies of Eq.~\eqref{eq:3-Exacte-E-CHO} (solid for the ground state, dashed for the excited states). The first 14 epochs are not plotted for clarity.}
    \label{fig:variational-energy-k}
\end{figure}

\subsection{Results}

We study the same complex scalar theory as in the two-point correlator approach with $M=0.25$. At each training epoch,  $\text{N}_{\mathrm{cf}}=10^3$ configurations are sampled using the Metropolis-Hastings algorithm~\cite{joseph2020}, with $10$ Monte Carlo sweeps between saved configurations.

To assess the choice of hidden-layer size, we first performed ground-state optimizations with the NQS architecture of Fig.~\ref{fig:ansatz-cho-nhid-1} and $N_h=1,2,4,8,16$, as shown in Fig.~\ref{fig:variational-energy-nhid-gs-convergence}. Increasing the number of hidden nodes, and hence the flexibility of the ansatz, neither accelerates convergence to the exact ground-state energy nor reduces the final statistical errors for the same number of training epochs. We therefore use $N_h=1$, the simplest architecture for all energy levels studied.

With this choice, five separate optimizations are performed, one for each state $j=0,1,2,3,4$. Fig.~\ref{fig:variational-energy-k} shows the variational energies $\mathcal{E}_{\boldsymbol{\theta},j}$ over the last 10 training epochs for each state $j$; the full training epoch range is shown and discussed in App.~\ref{subsec:additional-plots}. The values of $w$ chosen are $0.25,0.50,0.75,1.00,1.25$, respectively.
The five energy estimates approach their corresponding exact eigenvalues in Eq.~\eqref{eq:3-Exacte-E-CHO}, while the residual bounds and statistical errors decrease as the variational wave functions become closer to the Hamiltonian eigenstates.
\begin{figure}[bp]
    \centering
    \includegraphics[scale=1]{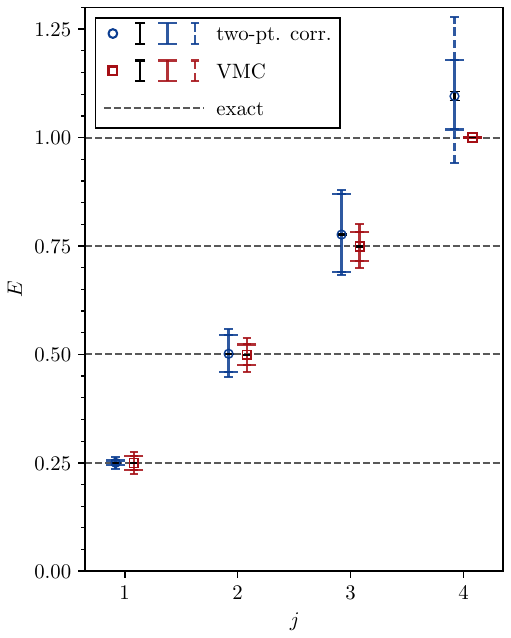}
     \caption{Comparison of the energies obtained from the two-point correlation function (blue open circles) and the VMC methods (red open squares). Both results are horizontally shifted for clarity. Exact vacuum-subtracted energies are represented by black dashed lines (solid line for the ground state). Black error bars represent  statistical uncertainties, while blue and red error bars stand for the two-point correlation function and VMC residual bounds, respectively. Dashed error bars represent the errors in the residual bounds.}
    \label{fig:comparison-energy}
\end{figure}
\begin{figure*}[tp]
    \includegraphics[scale=1]{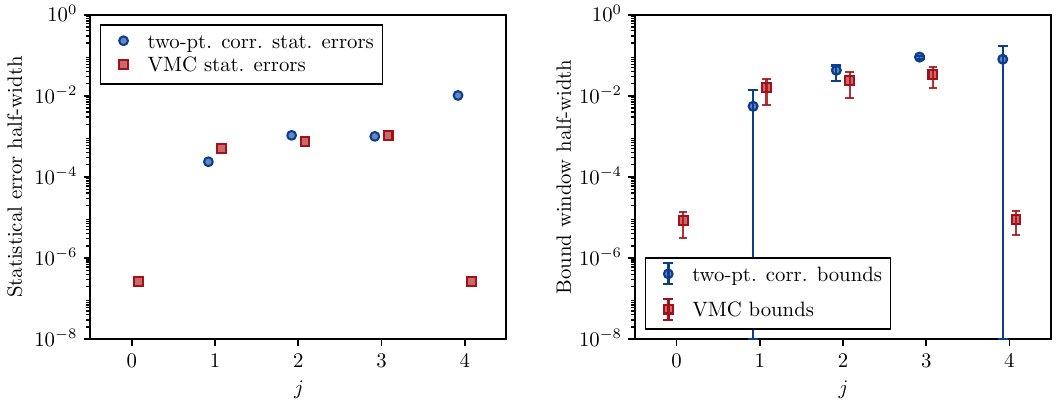}
    \caption{Statistical uncertainties (left) and residual-bound half-widths (right) for the energies shown in Fig.~\ref{fig:comparison-energy}. For the VMC method, subtracting the estimated vacuum energy also introduces its uncertainty into each excited-state gap. Statistical errors are therefore added in quadrature, and residual-bound half-widths are added linearly. The VMC vacuum gap is zero by construction; for this state, we display the statistical uncertainty and residual-bound half-width of the absolute vacuum energy. }
    \label{fig:comparison-errors-bounds}
\end{figure*}
\begin{figure*}[tp]
    \centering
    \includegraphics[scale=1]{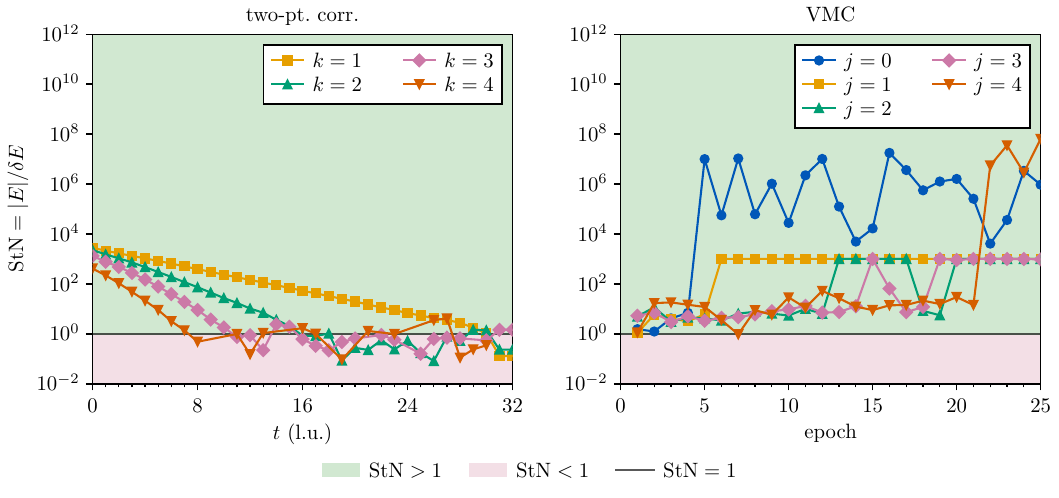}
    \caption{
    Signal-to-noise ratio of the energy values obtained with the two-point correlator (left) and VMC (right) approaches. The green area represents a signal-to-noise ratio greater than one, whereas the red area represents the region where noise dominates over the signal. The two regions are separated by a black line, which corresponds to a signal-to-noise ratio equal to one. }
    \label{fig:comparison-nts}
\end{figure*}
\section{Comparison}
\label{sec:comparison}
To compare the results of spectroscopy from the two-point correlator and VMC approaches, two adjustments are required.
First, the two methods give access to different quantities. The VMC method provides direct access to the energy eigenvalues $\mathcal{E}_j$, whereas the two-point correlator method gives energy gaps relative to the vacuum, $E_j$, as follows from the spectral decomposition in Eq.~\eqref{eq:2-cabt-spectral}. We therefore subtract the VMC estimate of the vacuum energy, $\mathcal{E}_{\boldsymbol{\theta},0}$, from each variational energy of the VMC approach. To account for the bounds on both energies, we construct the interval for each gap by subtracting the upper vacuum endpoint from the lower excited-state endpoint, and the lower vacuum endpoint from the upper excited-state endpoint. The resulting gaps can then be compared directly with the exact vacuum-subtracted energies $E_j = jM$. The statistical uncertainty of each excited-state gap is obtained by combining the uncertainties of the excited-state and vacuum energies in quadrature.

Second, the exact vacuum-subtracted energies obtained from the transfer matrix differ from those of the continuum Hamiltonian because of the discretization of Euclidean time. We quantify these  lattice artifacts as the difference between the two sets of exact energies:
\begin{equation}
    \epsilon_j = j \left(2\text{ arcsinh}\left(\frac{M}{2}\right)  - M\right).
\end{equation}
These lattice artifacts are subtracted from energy eigenvalues determined from the Euclidean correlators.

Figure~\ref{fig:comparison-energy} shows the resulting computed energy eigenvalues relative to the vacuum for the two approaches. The two-point correlator values are obtained from the effective energies shown previously in Fig.~\ref{fig:effective-mass-k} at time $t^*$, whereas the variational values are obtained from the last epoch in Fig.~\ref{fig:variational-energy-k}.

Figure~\ref{fig:comparison-errors-bounds} shows that the VMC approach performs better in terms of statistical precision, and yields smaller residual bounds. The two methods behave very differently with respect to the signal-to-noise ratio, as illustrated in Fig.~\ref{fig:comparison-nts}. In the two-point correlator approach, the StN ratio degrades exponentially at large Euclidean times, whereas in the VMC approach it increases with the number of iterations until it saturates. Thus, not only is the StN problem absent in the Hamiltonian formulation, but the optimization itself improves the StN ratio: as the trial state approaches the target eigenstate, both the variance of the energy estimator and the excited-state contamination decrease.
\section{Conclusion}
\label{sec:conclusion}

In this work, we have performed a comparative study of the two-point correlator and VMC approaches to the determination of low-lying energy eigenvalues in a quantum field theory. Within the two-point correlator formulation, we have successfully extracted the energies of the first four states from two-point correlation functions. In parallel, we have carried out a VMC calculation in the Hamiltonian framework using NQS, constructing suitable ansatzes capable of accurately approximating the corresponding energy eigenstates. Furthermore, we have computed residual bounds in both formulations, providing a quantitative assessment of the accuracy of the extracted energies.

Our results highlight important differences between the two approaches. In the two-point correlator formulation, the extraction of excited-state energies is limited by the deterioration of the signal-to-noise ratio and by contributions from excited states. In contrast, the VMC approach shifts much of this difficulty to the optimization of the trial wavefunctions. As the NQS are optimized towards the target eigenstates, the contamination from other states is reduced, thereby improving the signal-to-noise ratio of the energy estimators. In the system considered here, this allows the VMC approach to achieve more precise energy determinations with substantially fewer Monte Carlo samples, suggesting a potential reduction in computational resources.

Nevertheless, the better performance observed for the VMC approach in the present study does not necessarily extend to more complex field theories. The relatively simple structure of the model considered here allows for sufficiently expressive ansatzes that can be efficiently optimized. However, an appealing feature of the VMC approach is that improving the trial wavefunctions simultaneously addresses both the contamination from unwanted eigenstates and the statistical fluctuations of the energy estimator. This provides a natural avenue for systematic improvement, even in situations where the VMC approach may initially be less competitive than its two-point correlator counterpart. The main challenge then lies in constructing sufficiently expressive ansatzes while retaining the ability to efficiently optimize them. Addressing this challenge in increasingly complex field theories, particularly in gauge theories, constitutes a natural direction for future work towards the development of Hamiltonian variational methods for QCD.

\begin{acknowledgments}
This research has been partially supported by the projects PID2020-118758GB-I00, PID2023-147458NB-C21 and CEX2023-001292-S funded by MICIU/AEI/10.13039/501100011033. RJP is supported in part by the U.S. Department of Energy, Office of Science under grant Contract Number DE-SC0011090 and by the SciDAC5 award DE-SC0023116. We also acknowledge the NYX computation cluster of the \textit{Institut de Ciències del Cosmos de la Universitat de Barcelona,} and the use of OpenAI GPT-6 model to refine the plotting scripts used to produce the figures. All data, analyses, and results were generated by the authors.
\end{acknowledgments}

\appendix
\section{Variational Monte Carlo}
\label{app:VMC}
\subsection{Cost function gradients}
\label{subsec:cost-function}
We consider the cost function
\begin{equation}\label{eq:app-cost-function}
    \mathcal C_{\boldsymbol{\theta}}
    =
    \frac{\langle\Psi_{\boldsymbol{\theta}}|\hat J|
                  \Psi_{\boldsymbol{\theta}}\rangle}
         {\langle\Psi_{\boldsymbol{\theta}}|
                  \Psi_{\boldsymbol{\theta}}\rangle},
\end{equation}
where
\begin{equation} \label{eq:app-cost-function-operator}
    \hat J =
    \begin{cases}
        \hat H, & \text{for the ground state},\\
        (\hat H-w)^2, & \text{for excited states}.
    \end{cases}
\end{equation}
We assume that the variational parameters $\boldsymbol{\theta}$ are real, that $\hat H$ is Hermitian and independent
of $\boldsymbol{\theta}$, and that the target energy $w$ is real and fixed.

Differentiating Eq.~\eqref{eq:app-cost-function} and using the Hermiticity of $\hat J$, the contributions from the bra
and the ket combine into twice the real part, while the derivative of 
the normalization yields the term 
$-\mathcal C_{\boldsymbol{\theta}}$. Thus,
\begin{equation}
    \nabla_{\boldsymbol{\theta}}\mathcal C_{\boldsymbol{\theta}}
    =
    \frac{
        2\operatorname{Re}
        \langle\nabla_{\boldsymbol{\theta}}\Psi_{\boldsymbol{\theta}}|
        (\hat J-\mathcal C_{\boldsymbol{\theta}})
        |\Psi_{\boldsymbol{\theta}}\rangle
    }{
        \langle\Psi_{\boldsymbol{\theta}}|
               \Psi_{\boldsymbol{\theta}}\rangle
    }.
\end{equation}
Writing this expression as an average over
$p_{\boldsymbol{\theta}}\propto|\Psi_{\boldsymbol{\theta}}|^2$
gives
\begin{equation}
\label{eq:nablacost}
    \begin{split}
        \nabla_{\boldsymbol{\theta}}\mathcal C_{\boldsymbol{\theta}}
        = 2\operatorname{Re}\Big\langle&
        \left(
            \nabla_{\boldsymbol{\theta}}
            \log\Psi^*_{\boldsymbol{\theta}}
        \right)
        (J_{\boldsymbol{\theta}}^{\text{loc}}-\mathcal C_{\boldsymbol{\theta}})
        \Big\rangle_{p_{\boldsymbol{\theta}}},
    \end{split}
\end{equation}
where $ J_{\boldsymbol{\theta}}^{\text{loc}}(\Phi) = \Psi_{\boldsymbol{\theta}}^{-1}(\Phi)(\hat J\Psi_{\boldsymbol{\theta}})(\Phi).$
For the two objectives,
\begin{equation}
   J_{\boldsymbol{\theta}}^{\text{loc}} =
    \begin{cases}
        \mathcal E_{\boldsymbol{\theta}}^{\text{loc}},
        & \text{ground state},\\[3pt]
        \begin{aligned}
            &\mathcal E_{\boldsymbol{\theta}}^{\text{loc},2}-2w\mathcal E_{\boldsymbol{\theta}}^{\text{loc}}
            +w^2,
        \end{aligned}
        & \text{excited states},
    \end{cases}
\end{equation}
where $\mathcal E_{\boldsymbol{\theta}}^{\text{loc},2}=\psi_{\boldsymbol{\boldsymbol{\theta}}}^{-1}\hat H^2\psi_{\boldsymbol{\boldsymbol{\theta}}}.$
For configurations $\Phi_i$ sampled from
$p_{\boldsymbol{\theta}}$, we estimate the gradient as
\begin{equation}
    \begin{split}
        \overline{
            \nabla_{\boldsymbol{\theta}}
            \mathcal C_{\boldsymbol{\theta}}
        }
        =
        \frac{2}{N_{\mathrm{cf}}}
        \sum_{i=1}^{N_{\mathrm{cf}}}
        \operatorname{Re}\Big[
        &\left(
            \nabla_{\boldsymbol{\theta}}
            \log\Psi^*_{\boldsymbol{\theta}}(\Phi)
        \right)\big|_{\Phi=\Phi_i}
        \\
        &{}\times
        \left(
           J_{\boldsymbol{\theta}}^{\text{loc}}(\Phi_i)
            -\overline{J_{\boldsymbol{\theta}}^{\text{loc}}}
        \right)
        \Big],
    \end{split}
\end{equation}
with the sample mean
\begin{equation}
    \overline{J_{\boldsymbol{\theta}}^{\text{loc}}}
    =
    \frac{1}{\text{N}_{\mathrm{cf}}} \sum_{i=1}^{\text{N}_{\mathrm{cf}}}J_{\boldsymbol{\theta}}^{\text{loc}}(\Phi_i)\approx \mathcal C_{\boldsymbol{\theta}}.
\end{equation}

In this form, the only explicit parameter derivatives act on
$\log\Psi^*_{\boldsymbol{\theta}}$ and can be evaluated by automatic differentiation. The parameter dependence of both the local observables and the sampling distribution has already been accounted for in deriving Eq.\eqref{eq:nablacost}, so neither needs to be differentiated explicitly. This simplifies the computational graph considerably, particularly for $\hat H^2$, whose local estimator already involves field derivatives up to fourth order.

\subsection{Additional plots}
\label{subsec:additional-plots}
\begin{figure}[b!]
    \centering
    \includegraphics[width=\columnwidth]{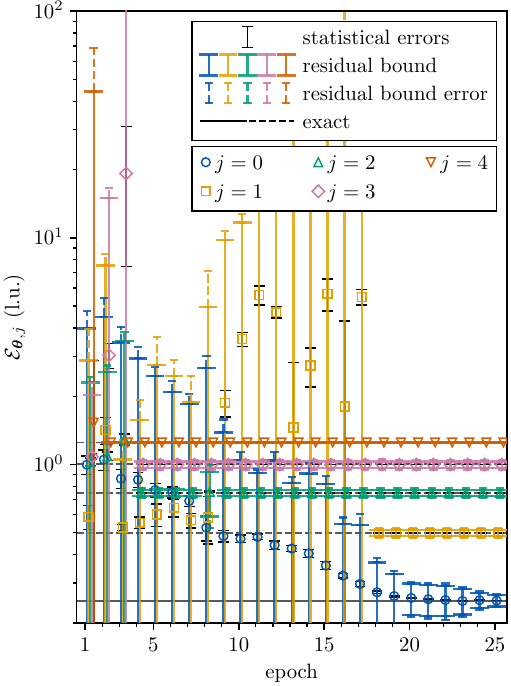}
    \caption{Variational energy estimates as a function of the training epoch for all epochs explored and for each state $j$. Markers and black error bars show the estimates and their errors respectively. Colored error bars of the same color show the bound window while dashed colored error bars indicate the statistical error of the bound, estimated via bootstrap resampling.}
    \label{fig:variational-energies-zoomed-out}
\end{figure}
Figure~\ref{fig:variational-energies-zoomed-out} complements the variational energy plots (see Fig.~\ref{fig:variational-energy-k}) by showing the full range of epochs. The different behavior of the ground and excited states reflects the choice of objective in Eqs.~\eqref{eq:app-cost-function} and~\eqref{eq:app-cost-function-operator}. 
For $j=0$, the cost is the variational energy itself, so its minimization favors lower energies. For $j>0$, however, the objective is:
\begin{equation}
    \langle(\hat H-w)^2\rangle_{\boldsymbol{\theta}} =\operatorname{Var}_{\boldsymbol{\theta}}(\hat H) +(\mathcal E_{\boldsymbol{\theta}}-w)^2.
\end{equation}
Its minimization therefore favors an energy eigenstate with eigenvalue closest to the prescribed target $w$, within the states accessible to the variational ansatz, rather than the lowest-energy state. Consequently, the excited-state energy estimates do not monotonically decrease as a function of epochs.
\section{Two-point correlation function approach}
\subsection{$t_0$ and $t_{\text{ref}}$}
\label{subsec:t0-tref}
\begin{figure}[b]
    \centering
    \includegraphics[width=\columnwidth]{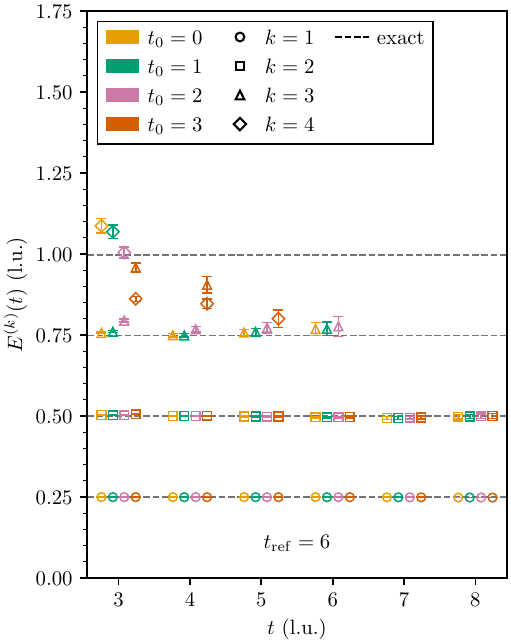}
    \caption{Effective energies obtained from the optimized correlation
    functions for different source times $t_0$ at fixed reference time
    $t_{\mathrm{ref}}=6$. Colors distinguish the source time, while marker
    shapes identify the four states. Error bars show statistical
    uncertainties, and black dashed lines indicate the exact lattice
    energies. Points at each lattice time are shifted horizontally for
    clarity.}
    \label{fig:effective-mass-vary-t0}
\end{figure}

\begin{figure}
    \centering
    \includegraphics[width=\columnwidth]{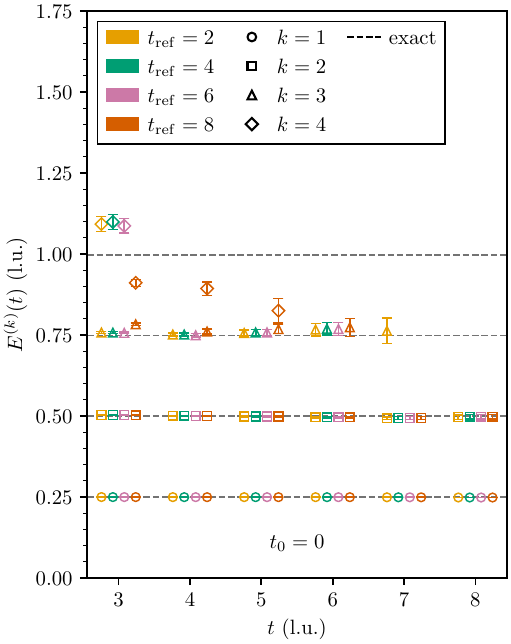}
    \caption{Effective energies obtained from the optimized correlation
    functions for different reference times $t_{\mathrm{ref}}$ at fixed
    source time $t_0=0$. Colors distinguish the reference time, while marker
    shapes identify the four states. Error bars show statistical
    uncertainties, and black dashed lines indicate the exact lattice
    energies. Points at each lattice time are shifted horizontally for
    clarity.}
    \label{fig:effective-mass-vary-tref}
\end{figure}

To assess the robustness of these results with respect to the choice of $(t_0,t_{\mathrm{ref}})$, we varied $t_{\mathrm{ref}}$ at fixed $t_0=0$ and $t_0$ at fixed $t_{\mathrm{ref}}=6$, as shown in Figs.~\ref{fig:effective-mass-vary-t0} and~\ref{fig:effective-mass-vary-tref}. The effective energies exhibit a weak dependence on $t_{\mathrm{ref}}$ for $t_{\mathrm{ref}}=2,4,6$ at $t_0=0$. However, increasing $t_{\mathrm{ref}}$ to 8 or increasing $t_0$ leads to more fluctuations in the higher energy levels. The choice $(t_0,t_{\mathrm{ref}})=(0,6)$ therefore lies within a region of weak sensitivity to $t_{\mathrm{ref}}$, while retaining access to the earliest time separations.
\clearpage
\bibliography{references}

@article{parisi,
    author = "Parisi, G.",
    title = "{The Strategy for Computing the Hadronic Mass Spectrum}",
    doi = "10.1016/0370-1573(84)90081-4",
    journal = "Phys. Rept.",
    volume = "103",
    pages = "203--211",
    year = "1984"
}

@inproceedings{lepage,
    author = "Lepage, G. P.",
    title = "{\href{https://cds.cern.ch/record/206049}{The Analysis of Algorithms for Lattice Field Theory}}",
    booktitle = "{From Actions to Answers: Proceedings of the 1989 Theoretical Advanced Study Institute in Elementary Particle Physics}",
    address = "Boulder, CO, USA",
    pages = "97--120",
    year = "1989"
}

@article{luscher1,
  author  = {L{\"u}scher, Martin},
  title   = {Volume Dependence of the Energy Spectrum in Massive Quantum Field Theories. II. Scattering States},
  journal = {Communications in Mathematical Physics},
  volume  = {105},
  number  = {2},
  pages   = {153--188},
  year    = {1986},
  doi     = {10.1007/BF01211097}
}

@article{luscer2,
  author  = {L{\"u}scher, Martin},
  title   = {Two-Particle States on a Torus and Their Relation to the Scattering Matrix},
  journal = {Nuclear Physics B},
  volume  = {354},
  pages   = {531--578},
  year    = {1991},
  doi     = {10.1016/0550-3213(91)90366-6}
}

@article{wagman-baryon-statistics,
    author = "Wagman, Michael L. and Savage, Martin J.",
    title = "{Statistics of Baryon Correlation Functions in Lattice QCD}",
    eprint = "1611.07643",
    archivePrefix = "arXiv",
    primaryClass = "hep-lat",
    doi = "10.1103/PhysRevD.96.114508",
    journal = "Phys. Rev. D",
    volume = "96",
    number = "11",
    pages = "114508",
    year = "2017"
}

@article{single-hadron-correlators,
    author = "Beane, Silas R. and Detmold, William and Luu, Thomas C. and Orginos, Kostas and Parre{\~n}o, Assumpta and Savage, Martin J. and Torok, Aaron and Walker-Loud, Andr{\'e}",
    title = "{High Statistics Analysis using Anisotropic Clover Lattices: (I) Single Hadron Correlation Functions}",
    eprint = "0903.2990",
    archivePrefix = "arXiv",
    primaryClass = "hep-lat",
    reportNumber = "UNH-09-01, JLAB-THY-09-960, NT@UW-09-08, ICCUB-09-184, ATHENA-PUB-09-012",
    doi = "10.1103/PhysRevD.79.114502",
    journal = "Phys. Rev. D",
    volume = "79",
    pages = "114502",
    year = "2009"
}

@article{phase-unwrapping,
    author = "Detmold, William and Kanwar, Gurtej and Wagman, Michael L.",
    title = "{Phase Unwrapping and One-Dimensional Sign Problems}",
    eprint = "1806.01832",
    archivePrefix = "arXiv",
    primaryClass = "hep-lat",
    reportNumber = "MIT-CTP/5023, MIT-CTP-5023",
    doi = "10.1103/PhysRevD.98.074511",
    journal = "Phys. Rev. D",
    volume = "98",
    number = "7",
    pages = "074511",
    year = "2018"
}

@article{Wagman:2024rid,
    author = "Wagman, Michael L.",
    title = "{Lanczos Algorithm, the Transfer Matrix, and the Signal-to-Noise Problem}",
    eprint = "2406.20009",
    archivePrefix = "arXiv",
    primaryClass = "hep-lat",
    reportNumber = "FERMILAB-PUB-24-0320-T",
    doi = "10.1103/pcvc-734h",
    journal = "Phys. Rev. Lett.",
    volume = "134",
    number = "24",
    pages = "241901",
    year = "2025"
}

@article{Hackett:2024nbe,
    author = "Hackett, Daniel C. and Wagman, Michael L.",
    title = "{Block Lanczos algorithm for lattice QCD spectroscopy and matrix elements}",
    eprint = "2412.04444",
    archivePrefix = "arXiv",
    primaryClass = "hep-lat",
    reportNumber = "FERMILAB-PUB-24-0875-T",
    doi = "10.1103/fp74-q35q",
    journal = "Phys. Rev. D",
    volume = "112",
    number = "1",
    pages = "014514",
    year = "2025"
}

@article{Abbott:2025yhm,
    author = "Abbott, Ryan and Hackett, Daniel C. and Fleming, George T. and Pefkou, Dimitra A. and Wagman, Michael L.",
    title = "{Filtered Rayleigh-Ritz and the Prony-Ritz equivalence class}",
    eprint = "2503.17357",
    archivePrefix = "arXiv",
    primaryClass = "hep-lat",
    reportNumber = "FERMILAB-PUB-25-0131-T, MIT-CTP/5849",
    doi = "10.1103/w8h9-rr32",
    journal = "Phys. Rev. E",
    volume = "114",
    number = "1",
    pages = "015302",
    year = "2026"
}

@misc{Detmold:2026shh,
    author = "Detmold, William and Grebe, Anthony V. and Hackett, Daniel C. and Illa, Marc and Perry, Robert J. and Shanahan, Phiala E. and Wagman, Michael L.",
    collaboration = "NPLQCD",
    title = "{Excited-state uncertainties in lattice-QCD calculations of hadron masses and scattering phase shifts}",
    eprint = "2601.22273",
    archivePrefix = "arXiv",
    primaryClass = "hep-lat",
    reportNumber = "FERMILAB-PUB-26-0040-T,MIT-CTP/5997",
    month = "1",
    year = "2026"
}

@misc{Detmold:2026vjx,
    author = "Detmold, William and Grebe, Anthony V. and Hackett, Daniel C. and Illa, Marc and Perry, Robert J. and Shanahan, Phiala E. and Wagman, Michael L.",
    collaboration = "NPLQCD",
    title = "{Excited-state uncertainties in lattice-QCD calculations of multi-hadron systems}",
    eprint = "2601.22272",
    archivePrefix = "arXiv",
    primaryClass = "hep-lat",
    reportNumber = "FERMILAB-PUB-25-0667-T, MIT-CTP/5985",
    month = "1",
    year = "2026"
}

@article{Michael:1982gb,
    author = "Michael, Christopher and Teasdale, I.",
    title = "{Extracting Glueball Masses From Lattice {QCD}}",
    reportNumber = "LTH 96",
    doi = "10.1016/0550-3213(83)90674-0",
    journal = "Nucl. Phys. B",
    volume = "215",
    pages = "433--446",
    year = "1983"
}

@article{Luscher:1990ck,
    author = "Luscher, Martin and Wolff, Ulli",
    title = "{How to Calculate the Elastic Scattering Matrix in Two-dimensional Quantum Field Theories by Numerical Simulation}",
    reportNumber = "DESY-90-010",
    doi = "10.1016/0550-3213(90)90540-T",
    journal = "Nucl. Phys. B",
    volume = "339",
    pages = "222--252",
    year = "1990"
}

@article{Detmold:2024iwz,
    author = "Detmold, William and Illa, Marc and Jay, William I. and Parre{\~n}o, Assumpta and Perry, Robert J. and Shanahan, Phiala E. and Wagman, Michael L.",
    collaboration = "NPLQCD",
    title = "{Constraints on the finite volume two-nucleon spectrum at m{\ensuremath{\pi}}{\ensuremath{\approx}}806{\,}{\,}MeV}",
    eprint = "2404.12039",
    archivePrefix = "arXiv",
    primaryClass = "hep-lat",
    reportNumber = "FERMILAB-PUB-24-0126-T, MIT-CTP/5700",
    doi = "10.1103/PhysRevD.111.114501",
    journal = "Phys. Rev. D",
    volume = "111",
    number = "11",
    pages = "114501",
    year = "2025"
}

@inproceedings{Fleming:2023zml,
    author = "Fleming, George T.",
    title = "{Beyond Generalized Eigenvalues in Lattice Quantum Field Theory}",
    booktitle = "{40th International Symposium on Lattice Field Theory}",
    eprint = "2309.05111",
    archivePrefix = "arXiv",
    primaryClass = "hep-lat",
    reportNumber = "FERMILAB-PUB-23-495-T",
    month = "9",
    year = "2023"
}

@article{Carleo:2016svm,
    author = "Carleo, Giuseppe and Troyer, Matthias",
    title = "{Solving the quantum many-body problem with artificial neural networks}",
    eprint = "1606.02318",
    archivePrefix = "arXiv",
    primaryClass = "cond-mat.dis-nn",
    doi = "10.1126/science.aag2302",
    journal = "Science",
    volume = "355",
    number = "6325",
    pages = "602--606",
    year = "2017"
}

@article{BMW:2008jgk,
    author = "Durr, S. and others",
    collaboration = "BMW",
    title = "{Ab-Initio Determination of Light Hadron Masses}",
    eprint = "0906.3599",
    archivePrefix = "arXiv",
    primaryClass = "hep-lat",
    doi = "10.1126/science.1163233",
    journal = "Science",
    volume = "322",
    pages = "1224--1227",
    year = "2008"
}

@misc{Rovira:2026ukp,
    author = "Rovira, Mart{\'i} and Greco, Vincenzo and Perry, Robert and Parre{\~n}o, Assumpta",
    title = "{A Variational Approach to Quantum Field Theory}",
    eprint = "2612.01827",
    archivePrefix = "arXiv",
    primaryClass = "hep-th",
    month = "12",
    year = "2026"
}

@article{Kronfeld:2012uk,
    author = "Kronfeld, Andreas S.",
    title = "{Twenty-first Century Lattice Gauge Theory: Results from the QCD Lagrangian}",
    eprint = "1203.1204",
    archivePrefix = "arXiv",
    primaryClass = "hep-lat",
    reportNumber = "FERMILAB-PUB-12-064-T",
    doi = "10.1146/annurev-nucl-102711-094942",
    journal = "Ann. Rev. Nucl. Part. Sci.",
    volume = "62",
    pages = "265--284",
    year = "2012"
}

@article{Saito:2017qpl,
    author = "Saito, Hiroki and Kato, Masaya",
    title = "{Machine learning technique to find quantum many-body ground states of bosons on a lattice}",
    eprint = "1709.05468",
    archivePrefix = "arXiv",
    primaryClass = "cond-mat.dis-nn",
    doi = "10.7566/JPSJ.87.014001",
    journal = "J. Phys. Soc. Jap.",
    volume = "87",
    pages = "014001",
    year = "2018"
}

@misc{Knuttel:2026cyb,
    author = {Kn{\"u}ttel, Daniel and Lehner, Christoph and Pfahler, Simon and Wettig, Tilo},
    title = "{Neural Quantum States for Scalar Lattice Field Theories}",
    eprint = "2612.07905",
    archivePrefix = "arXiv",
    primaryClass = "hep-lat",
    month = "12",
    year = "2026"
}

@article{Keeble:2019bkv,
    author = "Keeble, J. W. T. and Rios, A.",
    title = "{Machine learning the deuteron}",
    eprint = "1911.13092",
    archivePrefix = "arXiv",
    primaryClass = "nucl-th",
    doi = "10.1016/j.physletb.2020.135743",
    journal = "Phys. Lett. B",
    volume = "809",
    pages = "135743",
    year = "2020"
}

@article{Martyn:2022oll,
    author = "Martyn, John M. and Najafi, Khadijeh and Luo, Di",
    title = "{Variational Neural-Network Ansatz for Continuum Quantum Field Theory}",
    eprint = "2212.00782",
    archivePrefix = "arXiv",
    primaryClass = "quant-ph",
    reportNumber = "MIT-CTP/5491",
    doi = "10.1103/PhysRevLett.131.081601",
    journal = "Phys. Rev. Lett.",
    volume = "131",
    number = "8",
    pages = "081601",
    year = "2023"
}

@article{Medvidovic:2022kii,
    author = "Medvidovi{\'c}, Matija and Sels, Dries",
    title = "{Variational Quantum Dynamics of Two-Dimensional Rotor Models}",
    eprint = "2212.11289",
    archivePrefix = "arXiv",
    primaryClass = "quant-ph",
    doi = "10.1103/PRXQuantum.4.040302",
    journal = "PRX Quantum",
    volume = "4",
    number = "4",
    pages = "040302",
    year = "2023"
}

@article{Rovira:2024aqd,
    author = "Rovira, Mart{\'\i} and Perry, Robert and Parreno, Assumpta",
    title = "{A Variational Approach to Quantum Field Theory}",
    eprint = "2409.17887",
    archivePrefix = "arXiv",
    primaryClass = "hep-lat",
    doi = "10.22323/1.465.0036",
    journal = "PoS",
    volume = "QNP2024",
    pages = "036",
    year = "2025"
}

@article{Braga:2025qrt,
    author = "Braga, Kevin and Sato, Nobuo and Szczepaniak, Adam P.",
    title = "{Variational neural network approach to QFT in the field basis}",
    eprint = "2508.00173",
    archivePrefix = "arXiv",
    primaryClass = "hep-ph",
    reportNumber = "JLAB-THY-25-4428",
    doi = "10.1016/j.physletb.2026.140183",
    journal = "Phys. Lett. B",
    volume = "873",
    pages = "140183",
    year = "2026"
}

@misc{Bedaque:2026drs,
    author = "Bedaque, Paulo F. and Kumar, Hersh and Rajawat, Suryansh and Ridgway, Gregory",
    title = "{Neural Wavefunctions in Quantum Field Theory I: Asymptotic Freedom}",
    eprint = "2606.20791",
    archivePrefix = "arXiv",
    primaryClass = "hep-lat",
    month = "6",
    year = "2026"
}

@misc{Park:2026jth,
    author = "Park, Daeho",
    title = "{Neural spectroscopy reveals structure from a learned vacuum}",
    doi = "10.21203/rs.3.rs-9575599/v1",
    month = "5",
    year = "2026"
}

@article{Luo:2020stn,
    author = "Luo, Di and Carleo, Giuseppe and Clark, Bryan K. and Stokes, James",
    title = "{Gauge Equivariant Neural Networks for Quantum Lattice Gauge Theories}",
    eprint = "2012.05232",
    archivePrefix = "arXiv",
    primaryClass = "cond-mat.str-el",
    doi = "10.1103/PhysRevLett.127.276402",
    journal = "Phys. Rev. Lett.",
    volume = "127",
    number = "27",
    pages = "276402",
    year = "2021"
}

@article{Apte:2024vwn,
    author = "Apte, Anuj and Ashmore, Anthony and Cordova, Clay and Huang, Tzu-Chen",
    title = "{Deep learning lattice gauge theories}",
    eprint = "2405.14830",
    archivePrefix = "arXiv",
    primaryClass = "hep-lat",
    doi = "10.1103/PhysRevB.110.165133",
    journal = "Phys. Rev. B",
    volume = "110",
    number = "16",
    pages = "165133",
    year = "2024"
}

@article{Spriggs:2025sea,
    author = "Spriggs, Thomas and Greplova, Eliska and Carrasquilla, Juan and Nys, Jannes",
    title = "{Accurate Ground States of SU(2) Lattice Gauge Theory in 2+1D and 3+1D}",
    eprint = "2509.12323",
    archivePrefix = "arXiv",
    primaryClass = "hep-lat",
    doi = "10.1103/wsk2-qcvy",
    journal = "Phys. Rev. Lett.",
    volume = "136",
    number = "10",
    pages = "101902",
    year = "2026"
}

@article{Luo:2021gls,
    author = "Luo, Di and Chen, Zhuo and Hu, Kaiwen and Zhao, Zhizhen and Hur, Vera Mikyoung and Clark, Bryan K.",
    title = "{Gauge-invariant and anyonic-symmetric autoregressive neural network for quantum lattice models}",
    eprint = "2101.07243",
    archivePrefix = "arXiv",
    primaryClass = "cond-mat.str-el",
    doi = "10.1103/PhysRevResearch.5.013216",
    journal = "Phys. Rev. Res.",
    volume = "5",
    number = "1",
    pages = "013216",
    year = "2023"
}

@misc{Rouxinol:2026vjl,
    author = "Rouxinol, Gabriel and Bender, Julian and Emonts, Patrick and Grossi, Michele and Halimeh, Jad C.",
    title = "{Quantum Phase Diagram of the $2+1$D Untruncated SU$(2)$ Lattice Gauge Theory with Dynamical Fermions}",
    eprint = "2607.26132",
    archivePrefix = "arXiv",
    primaryClass = "hep-lat",
    month = "7",
    year = "2026"
}

@article{Bender:2023gwr,
    author = "Bender, Julian and Emonts, Patrick and Cirac, J. Ignacio",
    title = "{Variational Monte Carlo algorithm for lattice gauge theories with continuous gauge groups: A study of (2+1)-dimensional compact QED with dynamical fermions at finite density}",
    eprint = "2304.05916",
    archivePrefix = "arXiv",
    primaryClass = "hep-lat",
    doi = "10.1103/PhysRevResearch.5.043128",
    journal = "Phys. Rev. Res.",
    volume = "5",
    number = "4",
    pages = "043128",
    year = "2023"
}

@misc{Rouxinol:2026eur,
    author = "Rouxinol, Gabriel and Bender, Julian and Grossi, Michele and Emonts, Patrick and Halimeh, Jad C.",
    title = "{Neural quantum states for non-Abelian lattice gauge theories with dynamical fermions}",
    eprint = "2607.26131",
    archivePrefix = "arXiv",
    primaryClass = "hep-lat",
    month = "7",
    year = "2026"
}

@article{Cybenko:1989iql,
    author = "Cybenko, G.",
    title = "{Approximation by superpositions of a sigmoidal function}",
    doi = "10.1007/BF02551274",
    journal = "Math. Control Signals Syst.",
    volume = "2",
    number = "4",
    pages = "303--314",
    year = "1989"
}

@article{Lovato:2026erx,
    author = "Lovato, Alessandro and Carleo, Giuseppe and Fore, Bryce and Hjorth-Jensen, Morten and Kim, Jane and Rios, Arnau and Rocco, Noemi",
    title = "{Neural-network quantum states for the nuclear many-body problem}",
    eprint = "2602.13826",
    archivePrefix = "arXiv",
    primaryClass = "nucl-th",
    reportNumber = "FERMILAB-PUB-26-0101-PPD",
    doi = "10.1016/j.ppnp.2026.104273",
    journal = "Prog. Part. Nucl. Phys.",
    volume = "152",
    pages = "104273",
    year = "2027"
}

@article{Temple:1928,
  author  = {Temple, G.},
  title   = {The theory of {R}ayleigh's principle as applied to continuous systems},
  journal = {Proc. R. Soc. Lond. A},
  volume  = {119},
  pages   = {276--293},
  year    = {1928},
  doi     = {10.1098/rspa.1928.0098}
}

@article{Kato:1949,
  author  = {Kato, T.},
  title   = {On the Upper and Lower Bounds of Eigenvalues},
  journal = {J. Phys. Soc. Japan},
  volume  = {4},
  pages   = {334--339},
  year    = {1949},
  doi     = {10.1143/JPSJ.4.334}
}

@article{Davis:1970,
 ISSN = {00361429},
 URL = {http://www.jstor.org/stable/2949580},
 author = {Chandler Davis and W. M. Kahan},
 journal = {SIAM Journal on Numerical Analysis},
 number = {1},
 pages = {1--46},
 publisher = {Society for Industrial and Applied Mathematics},
 title = {The Rotation of Eigenvectors by a Perturbation. III},
 urldate = {2025-09-09},
 volume = {7},
 year = {1970}
}

@book{Parlett,
  title={The Symmetric Eigenvalue Problem},
  author={Parlett, B.N.},
  isbn={9780898714029},
  lccn={79027221},
  series={Classics in Applied Mathematics},
  url={https://books.google.com/books?id=uaYXlkHVPpEC},
  year={1980},
  publisher={Society for Industrial and Applied Mathematics}
}

@inproceedings{Parlett:1995,
  title={Do We Fully Understand the Symmetric {L}anczos Algorithm Yet},
  author={Beresford N. Parlett},
  year={1995},
  url={https://api.semanticscholar.org/CorpusID:118393921}
}

@book{Demmel:1997,
  author = {Demmel, James W.},
  doi = {10.1137/1.9781611971446},
  month = jan,
  publisher = {SIAM},
  title = {Applied Numerical Linear Algebra},
  year = 1997
}

@misc{Haas:2025,
      title={Sharp error bounds for approximate eigenvalues and singular values from subspace methods},
      author={Irina-Beatrice Haas and Yuji Nakatsukasa},
      year={2025},
      eprint={2506.01207},
      archivePrefix={arXiv},
      primaryClass={math.NA},
}

@misc{Detmold:2026tke,
    author = "Detmold, William and Fu, Yang and Grebe, Anthony V. and Hackett, Daniel C. and Hoffmann, Jakob and Illa, Marc and Perry, Robert J. and Shanahan, Phiala E. and Wagman, Michael L.",
    title = "{H-dibaryon bound state from QCD with $m_\pi/M_N = 1/2$}",
    eprint = "2612.06247",
    archivePrefix = "arXiv",
    primaryClass = "hep-lat",
    reportNumber = "FERMILAB-PUB-26-0704-T, INT-PUB-26-045, MIT-CTP/6139",
    month = "12",
    year = "2026"
}

@article{Wang1994,
  title = {Solving Schr\"{o}dinger’s equation around a desired energy: Application to silicon quantum dots},
  volume = {100},
  ISSN = {1089-7690},
  url = {http://dx.doi.org/10.1063/1.466486},
  DOI = {10.1063/1.466486},
  number = {3},
  journal = {The Journal of Chemical Physics},
  publisher = {AIP Publishing},
  author = {Wang,  Lin-Wang and Zunger,  Alex},
  year = {1994},
  month = Feb,
  pages = {2394–2397}
}

@article{MacDonald1934,
  title = {On the Modified Ritz Variation Method},
  volume = {46},
  ISSN = {0031-899X},
  url = {http://dx.doi.org/10.1103/PhysRev.46.828},
  DOI = {10.1103/physrev.46.828},
  number = {9},
  journal = {Physical Review},
  publisher = {American Physical Society (APS)},
  author = {MacDonald,  J. K. L.},
  year = {1934},
  month = Nov,
  pages = {828–828}
}

@book{Gattringer:2010zz,
  author    = {Gattringer, Christof and Lang, Christian B.},
  title     = {Quantum Chromodynamics on the Lattice: An Introductory Presentation},
  series    = {Lecture Notes in Physics},
  volume    = {788},
  publisher = {Springer},
  address   = {Berlin, Heidelberg},
  year      = {2010},
  doi       = {10.1007/978-3-642-01850-3}
}

@book{joseph2020,
    author        = {Joseph, Anosh},
    title         = {Markov Chain Monte Carlo Methods in Quantum
                     Field Theories: A Modern Primer},
    publisher     = {Springer},
    series        = {SpringerBriefs in Physics},
    year          = {2020},
    doi           = {10.1007/978-3-030-46044-0},
    eprint        = {1912.10997},
    archivePrefix = {arXiv},
    primaryClass  = {hep-th}
}

@misc{Spriggs:2026zik,
    author = "Spriggs, Thomas and Hands, Simon and Carrasquilla, Juan and Greplova, Eliska and Nys, Jannes",
    title = "{Unified Neural Ansatz for SU(2) Lattice Gauge Theory with Dynamical Fermions in 2+1 Dimensions}",
    eprint = "2612.19469",
    archivePrefix = "arXiv",
    primaryClass = "hep-lat",
    month = "12",
    year = "2026"
}

@article{Huang:1957im,
    author = "Huang, Kerson and Yang, C. N.",
    title = "{Quantum-mechanical many-body problem with hard-sphere interaction}",
    doi = "10.1103/PhysRev.105.767",
    journal = "Phys. Rev.",
    volume = "105",
    pages = "767--775",
    year = "1957"
}

@article{Lee:1957zzb,
    author = "Lee, T. D. and Huang, Kerson and Yang, C. N.",
    title = "{Eigenvalues and Eigenfunctions of a Bose System of Hard Spheres and Its Low-Temperature Properties}",
    doi = "10.1103/PhysRev.106.1135",
    journal = "Phys. Rev.",
    volume = "106",
    pages = "1135--1145",
    year = "1957"
}

@inproceedings{Lin:2026xgh,
    author = "Lin, Joshua and Kim, Jane and Lovato, Alessandro and Zhao, Yong",
    title = "{3+1d SU(3) Yang-Mills with the theta-term using neural-network quantum states}",
    booktitle = "{43rd International Symposium on Lattice Field Theory}",
    eprint = "2612.29381",
    archivePrefix = "arXiv",
    primaryClass = "hep-lat",
    month = "12",
    year = "2026"
}

\end{document}